\documentclass[pdflatex,sn-mathphys-num,iicol]{sn-jnl}

\usepackage{graphicx}
\usepackage{amsmath,amssymb}
\usepackage{booktabs}
\usepackage{array}
\usepackage{makecell}
\usepackage{placeins}
\usepackage{float}
\usepackage{algorithm}
\usepackage{algpseudocode}
\usepackage{url}

\usepackage{rotating}   %
\newcommand{\concat}{\mathbin{\|}}
\newcommand{\Shell}{\ensuremath{\mathcal{T}}}
\newcommand{\freshness}{\ensuremath{\varphi}}
\newcommand{\pkgtuple}{\langle \profile,\, N,\, \mathit{AD},\, \CAEAD,\, T \rangle}
\newcommand{\Kshell}{\ensuremath{K_{\mathrm{shell}}}}
\newcommand{\KAEAD}{\ensuremath{K_{\mathrm{AEAD}}}}
\newcommand{\Cshell}{\ensuremath{C_{\mathrm{shell}}}}
\newcommand{\CAEAD}{\ensuremath{C_{\mathrm{AEAD}}}}

\newcommand{\nb}{\ensuremath{n_{b}}}
\newcommand{\profile}{\ensuremath{\mathsf{profile}}}

\theoremstyle{thmstyleone}
\newtheorem{theorem}{Theorem}
\newtheorem{proposition}[theorem]{Proposition}
\theoremstyle{thmstyletwo}
\newtheorem{definition}{Definition}

\usepackage{xcolor}
\definecolor{linknavy}{RGB}{25,55,120}
\hypersetup{colorlinks=true,linkcolor=linknavy,citecolor=linknavy,urlcolor=linknavy}

\hypersetup{
  pdftitle={ARCAE: Reproducible Authenticated Image Protection with Parallel Content-Keyed Scheduling on Multicore and GPU Systems},
  pdflang={en-GB},
  pdfauthor={Mua'ad Alfarajat; Mustafa Ali Alzubi; Malik AL-Essa},
  pdfkeywords={Authenticated encryption; AEAD; Image encryption; KMAC256; Parallel scheduling; GPU; Region of interest},
  pdfsubject={Authenticated content-aware image encryption}}

\makeatletter
\newcommand{\suptab}[1]{%
  \@ifundefined{suptab@#1}{\textbf{??}}{\csname suptab@#1\endcsname}}
\newcommand{\supfig}[1]{%
  \@ifundefined{supfig@#1}{\textbf{??}}{\csname supfig@#1\endcsname}}
\makeatother

\expandafter\gdef\csname suptab@notation\endcsname{S1}
\expandafter\gdef\csname suptab@setup\endcsname{S2}
\expandafter\gdef\csname suptab@testvectors\endcsname{S3}
\expandafter\gdef\csname suptab@datasets\endcsname{S4}
\expandafter\gdef\csname suptab@crossdata\endcsname{S5}
\expandafter\gdef\csname suptab@usc\endcsname{S6}
\expandafter\gdef\csname suptab@implprofiles\endcsname{S7}
\expandafter\gdef\csname suptab@stats\endcsname{S8}
\expandafter\gdef\csname suptab@tamper_detail\endcsname{S9}
\expandafter\gdef\csname suptab@eqmetrics\endcsname{S10}
\expandafter\gdef\csname suptab@keysens\endcsname{S11}
\expandafter\gdef\csname suptab@nist\endcsname{S12}
\expandafter\gdef\csname suptab@gpu_equiv\endcsname{S13}
\expandafter\gdef\csname suptab@gpu_throughput\endcsname{S14}
\expandafter\gdef\csname suptab@gpu_ledger\endcsname{S15}
\expandafter\gdef\csname suptab@gpu_ablation\endcsname{S16}
\expandafter\gdef\csname suptab@gpu_memory\endcsname{S17}
\expandafter\gdef\csname suptab@gpu_roi\endcsname{S18}
\expandafter\gdef\csname suptab@blocksize\endcsname{S19}
\expandafter\gdef\csname suptab@memory\endcsname{S20}
\expandafter\gdef\csname suptab@cpa\endcsname{S21}
\expandafter\gdef\csname supfig@cpa\endcsname{S1}

\begin{document}

\title[ARCAE: Parallel Content-Keyed Scheduling on Multicore and GPU Systems]{ARCAE: Reproducible Authenticated Image Protection with Parallel Content-Keyed Scheduling on Multicore and GPU Systems}

\author*[1]{\fnm{Mua'ad} \sur{Alfarajat}}\email{m.abufaraj@ju.edu.jo}
\author[2,3]{\fnm{Mustafa Ali} \sur{Alzubi}}\email{mustafa.zubi@sesame.org.jo}
\author[4]{\fnm{Malik} \sur{AL-Essa}}\email{m.alessa@ju.edu.jo}

\affil[1]{\orgdiv{Department of Computer Information Systems}, \orgname{The University of Jordan}, \orgaddress{\city{Aqaba}, \postcode{77110}, \country{Jordan}}}
\affil[2]{\orgdiv{Scientific Sector}, \orgname{Synchrotron-light for Experimental Science and Applications in the Middle East (SESAME)}, \orgaddress{\city{Al~Salt}, \postcode{19252}, \country{Jordan}}}
\affil[3]{\orgdiv{Computer Science Department}, \orgname{Princess Sumaya University for Technology (PSUT)}, \orgaddress{\city{Amman}, \postcode{11941}, \country{Jordan}}}
\affil[4]{\orgdiv{Computer Science Department}, \orgname{The University of Jordan}, \orgaddress{\city{Amman}, \postcode{11942}, \country{Jordan}}}

\abstract{Secure image pipelines at the edge need authentication, reproducible content-aware processing, and parallel execution. ARCAE composes authenticated encryption with associated data (AEAD), using the Advanced Encryption Standard in Galois/Counter Mode or a lightweight Ascon profile, with a reversible image-domain shell. A standardized keyed derivation function (KMAC256) generates independent per-block schedules from a protected image digest, nonce, and block index, removing ciphertext-chain dependencies and enabling multicore and graphics processing unit execution. The encrypted payload carries the digest, the region-of-interest field, and the shell output, so the receiver verifies the tag before inverting anything. Across 2183 images from four datasets, processor and accelerator shell outputs matched byte for byte; 48 authenticated round trips recovered exactly and 48 tamper cases were rejected. At $2048^2$, eight cores reached $4.44\times$ the single-core throughput. Accelerator measurements establish device-shell feasibility; host schedule derivation remains the bottleneck. Test vectors, code, and measured results are archived.}
\makeatletter
\g@addto@macro\@keywords{\par\addvspace{8pt}{\keywordfont \textbf{Preprint note.} This is the manuscript as submitted to \emph{Cluster Computing}, before peer review; it has since been accepted for publication there. Two statements are corrected in the published article. The $4.44\times$ eight-core figure was measured with eight frames encrypted at once, one per core, not with one frame split across eight cores. The DNA-derived substitution, called nonlinear in the description of the mixing pass, is affine.\par}}
\makeatother
\maketitle

\begin{figure*}[tp]
\centering
\includegraphics[width=\linewidth]{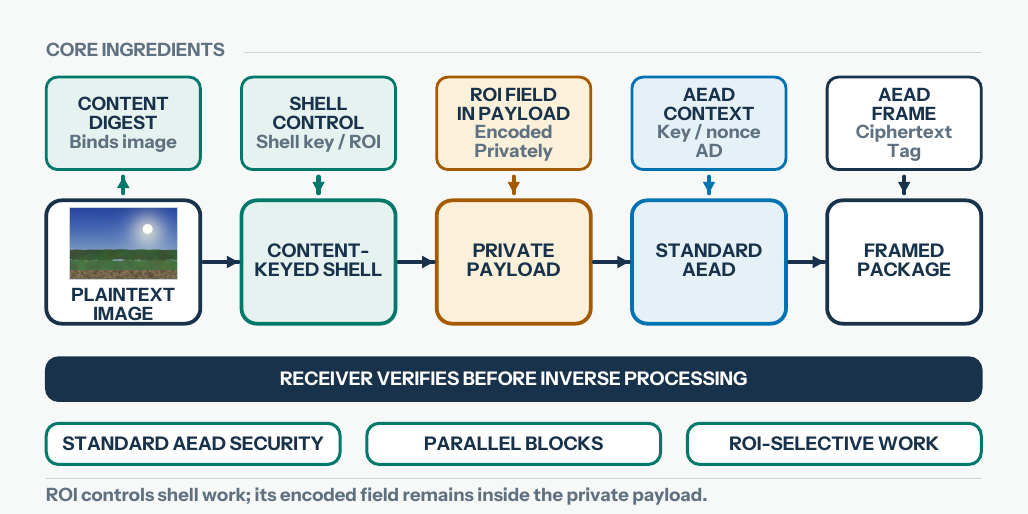}
\caption{ARCAE architecture and verification boundary. The standardized AEAD encloses the content-keyed shell; the receiver verifies before it inverts. Section~\ref{sec:scheme} specifies the construction}
\label{fig:graphical_abstract}
\end{figure*}

\section{Introduction}\label{sec:intro}

Images now make up much of the traffic on 5G and Internet-of-Things networks, and a large part of that traffic is sensitive: medical scans, satellite and aerial frames, surveillance video, personal photographs. Protecting it asks three things of a cipher at once. It has to keep up with a real link, it has to authenticate what it protects so a tampered frame is caught rather than trusted, and it has to read enough of the image to shield some regions more heavily than others. Few published designs manage all three together.

Those demands are sharpest at the network edge, which is where we aim this work. The devices that capture and forward sensitive imagery there, body-worn and in-room medical sensors, drones and satellite remote-sensing nodes, networked surveillance cameras, are short on power and compute and yet are still expected to stream frames in real time. What they need is usually sold separately: a lightweight authenticated mode for the smallest nodes alongside a high-throughput mode for the gateways behind them; integrity, so a tampered frame is turned away rather than quietly decrypted; and image-aware selective protection, so a deployment can allocate heavier image-domain shell processing to a lesion in a scan or a face in a surveillance frame while authenticating the complete frame under one AEAD tag; the AEAD protects every payload byte uniformly, and the region controls workload, not cryptographic strength. One observability caveat is stated up front: the public effective mixing value \texttt{none} can suggest that region mode may be active, although the fixed-length encrypted region field reveals neither the location nor the size of the region. We go after this setting directly with a single architecture: a constrained-device profile (Ascon-AEAD128, NIST SP~800-232), a parallel high-throughput profile (AES-256-GCM), region-of-interest operation, and authentication on every frame. The work sits at the level of IoT system security, putting image-level, privacy-preserving protection on the sensor node and the edge gateway and encrypting each frame on the device before it leaves, in settings such as smart-health monitoring, smart-city surveillance, and aerial remote sensing.

Two research lines have grown up in response, and each gets only halfway. One chases speed: parallel and multi-chaotic DNA pipelines spread confusion and diffusion across independent lanes and hit high throughput \cite{paralleldna2023,fastdna2024}, but they carry no authentication of their own and rarely give the receiver an authenticated, reproducible way to rebuild a plaintext-derived key stream. The other chases soundness: authenticated content-aware schemes, ours among them, bind the key stream to the image, hide the digest so the receiver can regenerate it, and reject tampered packets before any inverse step. Soundness costs them speed. Our own prior sequential content-aware cipher, re-implemented here in the shared harness, runs single-threaded at approximately $1.8$~MB/s in the shared harness (Table~\ref{tab:speedup_paper3}), whereas AES-GCM on AES-NI, VAES, and carry-less-multiplication hardware runs one to two orders of magnitude faster on the right platform \cite{drucker2019vaes}. The platforms are not the same, so we read the difference as an order-of-magnitude gap, not a controlled comparison.

That gap is what we set out to close, and it is not merely academic. Figure~\ref{fig:graphical_abstract} shows the shape of the answer: an unmodified standardized AEAD carries the security, a parallel content-keyed shell carries the image-domain work, and the receiver verifies before it inverts anything. Medical and remote-sensing pipelines push frames at $1024\times1024$ and beyond, the point where a 2~MB/s cipher, rather than the network, becomes the bottleneck. Our earlier work noted as much: the next gain would have to come from a vectorized or hardware implementation, and a shared-harness benchmark and a domain-specific evaluation were both still owed.

Framed for a systems audience, this is a parallel and heterogeneous-computing problem relevant to high-performance distributed environments, rather than a primitive-design one. Sensor tiers stream frames to gateway nodes, gateways aggregate and forward them across a network, and the protection layer has to keep up on whatever cores, SIMD lanes, and accelerators that tier provides. The obstacle is structural: an image cipher whose diffusion is chained through preceding ciphertext has a critical path linear in the image, so it cannot reduce the critical path within one frame on a multicore gateway or a GPU, no matter how it is implemented; independent frames can of course still be processed concurrently by any stateless per-frame cipher. Removing that dependency, rather than porting existing code to an accelerator, is the algorithmic step this paper takes, and we characterize the result in the terms a systems reader needs: work, span, measured throughput from one core to eight and onto a GPU, and the cost of each layer against an AEAD-only baseline.

Content-awareness, receiver reproducibility, and block-level parallelism tend to fight one another. A schedule that depends on the plaintext is easy to make sequential and hard for the receiver to reproduce without leaking which plaintexts are equal, which is exactly why earlier content-aware ciphers diffuse in series. Our way out is to derive each per-block schedule in counter form from an AEAD-protected image digest, and to reach it by composition rather than by inventing a new primitive. We name the construction ARCAE, for \emph{Authenticated Reproducible Content-Aware Encryption}. The name is not decorative: each term is a property the design has to hold at the same time, and the literature surveyed in Section~\ref{sec:related} holds them only in pairs. \emph{Authenticated} means confidentiality and integrity come from an unmodified standardized AEAD, not from a bespoke construction (Definition~\ref{def:ae}). \emph{Reproducible} means the receiver rebuilds the plaintext-derived schedule bit-exactly, on any platform, which is why no chaotic map is iterated anywhere in the design (Definition~\ref{def:rep}). \emph{Content-Aware} means the schedule is a function of the image itself, yet nothing derived from the plaintext is visible in the transcript (Definition~\ref{def:noleak}). The cipher has two layers. A standardized authenticated-encryption core handles confidentiality and integrity: AES-256-GCM \cite{nist80038d} on AES-NI and VAES platforms, where it runs at gigabyte-per-second speed, and an Ascon-AEAD128 profile intended for constrained devices, verified functionally here on the same x86 host rather than measured on constrained hardware, under NIST SP~800-232 \cite{nist800232}. On top of it sits a content-keyed DNA shell, a keyed substitution--permutation transform in the image domain whose schedules come from the image digest through a standardized keyed derivation function (KMAC256, NIST SP~800-185), and which supplies the image-domain diffusion and the region-of-interest operation. The shell descends from the chaos--DNA family of image ciphers, but it iterates no chaotic map, and we therefore do not describe it as chaotic: all of its scheduling randomness comes from a standardized keyed primitive, a deliberate choice so the schedule is bit-exactly reproducible on every platform (Section~\ref{sec:scheme}). The pivotal move is to cast diffusion in counter form: each block's schedule is built independently from the secret key, the per-image nonce, the image digest, and the block index $(K, N, D, i)$, and never from the previous ciphertext block, so GPU threads and SIMD lanes can take every block at once. Since each schedule depends on the digest $D$, changing a single pixel disturbs the schedule input of every block, which buys global plaintext sensitivity without a ciphertext chain; we measure the resulting avalanche with NPCR and UACI. A non-sequential global mixing pass then couples blocks without reintroducing a chain. The sender applies the shell first and wraps the digest and the shell output inside the AEAD package; the receiver verifies and decrypts that package, recovers the digest, and only then rebuilds the shell parameters, so no inverse step ever touches data that has not been authenticated.

We make four deliberately restrained contributions.

\begin{enumerate}
\item \textbf{Standardized keyed derivation with indexed block schedules.} All secret-keyed derivation uses KMAC256 (NIST SP~800-185) with domain-separating customization strings, and each block's schedule is produced by an independent keyed call carrying the block index, so any worker derives any block's schedule directly, no block depends on another block's ciphertext, and region-of-interest operation can skip both the permutation and its schedule derivation outside the region. An invertible butterfly pass adds a logarithmic-depth coupling topology across blocks, executing in $\log_2 n_b$ rounds of mutually independent pair updates.
\item \textbf{A checkable implementation and evaluation.} A canonical byte-level serialization (versioned associated data and ROI geometry), known-answer test vectors covering grayscale, RGB, padding, both AEAD profiles, and the ROI path, cross-backend byte-equivalence tests, dataset manifests with hashes, and a benchmark over Kodak, USC-SIPI, UC~Merced, and BraTS (including the real tumour masks) that always reports the AEAD-only baseline alongside the full construction, with timing scopes labelled explicitly.
\item \textbf{A versioned, authenticated image-protection container.} A specification and implementation that composes a standardized, unmodified AEAD (AES-256-GCM or Ascon-AEAD128) with a reversible image-domain transform under one verify-before-inverse package: the receiver rejects any modified package before the inverse transform runs, and the plaintext digest, the region-of-interest geometry, and the transform output all travel inside the AEAD-encrypted payload. The AEAD supplies the formal confidentiality and integrity guarantee; the transform is evaluated only for its stated image-domain functions and is not claimed to amplify that guarantee.
\item \textbf{Reproducible digest-conditioned scheduling without transcript leakage.} The per-image schedules are bound to an AEAD-protected SHA-256 digest that the receiver recovers only after authentication, so each frame's transform depends on its own content, is rebuilt exactly at the receiver, and no plaintext-derived value is ever visible on the wire (Definitions~\ref{def:rep} and~\ref{def:noleak}).
\end{enumerate}

We mean the contribution as architecture and engineering. Nothing here is a new hash, MAC, cipher, or chaotic map. The formal results of Section~\ref{sec:security} show that the composition inherits the security of the standardized core rather than leaning on a fresh hardness assumption: confidentiality and integrity come from the AEAD core, given a unique nonce and a correct implementation of the chosen profile, while the shell adds image-domain behaviour that a byte-stream AEAD simply does not have. We make no claim that the shell replaces, strengthens, or formally amplifies the AEAD guarantee.

The motivation and the contribution draw together as follows. Fast chaos- and DNA-based ciphers lean on throughput and skip built-in authentication; authenticated content-aware schemes keep their diffusion sequential. The design here closes the gap between them by pairing a standardized AEAD core with a content-keyed DNA shell and counter-form parallel diffusion, leaving the security anchored to standardized AEAD primitives while the shell does the digest-derived image-domain work and the GPU/SIMD parallelism.

The rest of the paper proceeds as follows. Section~\ref{sec:related} reviews fast chaos and DNA schemes, authenticated image encryption, AEAD standards, and GPU and SIMD image encryption. Section~\ref{sec:threat} sets the threat model and the design goals. Section~\ref{sec:scheme} details the proposed scheme. Section~\ref{sec:security} discusses security. Section~\ref{sec:setup} describes the experimental setup. Section~\ref{sec:results} reports and discusses results. Section~\ref{sec:limitations} states the limitations, and Section~\ref{sec:conclusion} concludes. Online Resource~1, Table~\suptab{notation} collects the notation used throughout.

\section{Related Work}\label{sec:related}

We read the literature against the four goals formalized in Section~\ref{sec:security}: standardized authenticated encryption (Definition~\ref{def:ae}), reproducible content-aware keying (Definition~\ref{def:rep}), no digest-level leakage of plaintext relations (Definition~\ref{def:noleak}), and parallel diffusion with no ciphertext chain (Theorem~\ref{thm:depth}). Five threads are relevant: content-aware chaotic encryption, DNA-based and parallel diffusion, AEAD standards, high-throughput implementation, and region-of-interest encryption.

\subsection{Chaotic and content-aware image encryption}

Chaos-based image ciphers exploit ergodicity, aperiodicity, and sensitivity to initial conditions to realize confusion and diffusion. One line builds large, sensitive key spaces from chaotic maps, for example a Collatz-augmented logistic-map key \cite{alhyari2024collatz}, a composite 2D logistic-map key resized to the image dimensions \cite{abufaraj2023crypto}, a H\'enon--logistic integration \cite{abufaraj2025jcp}, a chaotic cosine--logistic construction with a dual-stage confusion--diffusion architecture \cite{amutha2026cosine}, and a powered Chebyshev quadratic map driving dynamic permutation--diffusion \cite{boukansous2026chebyshev}. These confirm the value of chaotic keys, yet the key stays independent of the image it protects.

A larger, very active group ties the key stream to the plaintext. Image-key designs pair a secret image with a private key, as in the CASDC two-image cryptosystem \cite{abufaraj2022casdc}. More often the chaotic stream is seeded from a hash of the image: a plaintext-related random S-box from a hyperchaotic system for remote-sensing imagery \cite{li2024remote}, a 2D logistic-memristive map seeded by SHA-512 of the plaintext \cite{lai2024remote}, and a non-equilibrium multi-sized S-box driven by a 2D-SLEMS hyperchaotic map \cite{li2025slems}. Per-image keying improves differential behaviour and avoids reusing identical schedules, but the binding is delicate. Cryptanalysts recover equivalent keys and break enhanced plaintext-related ciphers by divide-and-conquer \cite{zhou2024break}, and DNA-chaos schemes have fallen when their dynamics or keying are weak \cite{Zhao2025CryptanalysisDNA}. Three failure modes recur: a seed the receiver cannot reproduce because it comes from the plaintext alone, chaotic parameters drawn per run but never regenerated for decryption, and an unverified claim of hyperchaos that careful parameter and Lyapunov analysis should have ruled out \cite{Shnawa2025OptimalParameters,hua2018lscm}. We keep one lesson from this: content-awareness pays off only when it is anchored to a real secret and made exactly reproducible at the receiver. In the terms of Section~\ref{sec:security}, they miss Definitions~\ref{def:rep} and~\ref{def:noleak} together: a schedule seeded from the plaintext alone is either not reproducible at the receiver, or made reproducible by exposing the seed, which leaks plaintext equality.

\subsection{DNA-based and parallel diffusion}

DNA coding maps pixels to nucleotide symbols and diffuses them through rule switching, addition, and complementation, usually over a chaotic schedule. The designs vary widely. Some pair SHA-256 with DNA encoding for multi-medical images \cite{wu2023dna} or add evolutionary operators to an improved four-dimensional system \cite{niu2024fourd}. Others lean on the chaotic map: RNA-style operations over a 2D-HELS map \cite{hels2024}, dynamic rule switching under an improved Tent map \cite{tentdna2025}, and a cross-feedback hyperchaotic system that ties each pixel's DNA rule to the previous one \cite{du2024crossfeedback}. A further group reshapes the scan or the alphabet, with DNA-Zigzag encoding under a 2D hyperchaotic map \cite{zigzag2025}, eight-base complementary rules and an extended Zigzag transform \cite{yang2025eightbase}, and a dynamic DNAS-box built from hyperchaos \cite{qiu2025dnasbox}. To raise speed, several works parallelize the DNA stage with a purpose-built chaotic map and parallel DNA coding \cite{paralleldna2023} or DNA coding over multiple chaotic systems for fast color images \cite{fastdna2024}, and DNA pipelines have been carried onto embedded GPUs, with a memristor-driven hyperchaotic DNA hybrid running on a Jetson TX2 \cite{ulutas2025jetson}. Butterfly-network topology itself also has precedent in image-cipher diffusion: Vidhya and Brindha diffuse through a butterfly-network connection pattern with decision-based permutation in a chaotic image cipher \cite{vidhya2020butterfly}. What distinguishes the butterfly pass here is therefore not the topology but its role and analysis: prior butterfly diffusion is driven by a chaotic keystream inside an unauthenticated cipher, whereas ARCAE's butterfly is a keyed, invertible mixing layer with per-round KMAC256-derived controls inside a standardized AEAD envelope, chosen for its logarithmic execution depth and its absence of a ciphertext chain (Theorem~\ref{thm:depth}). Almost all stop at confidentiality, with neither built-in authentication nor a reproducible, secret-anchored content-aware key stream.

\subsection{Authenticated encryption and AEAD standards}

Authenticated encryption binds confidentiality to integrity. Generic-composition analysis settled Encrypt-then-MAC as the sound ordering \cite{bellare2000relations,krawczyk2001order}, with HMAC as the standard MAC \cite{bellare1996hmac} and nonce-based encryption as the route to probabilistic security without fragile per-message randomness \cite{rogaway2004nonce}. Two standardized constructions anchor this paper. AES-GCM \cite{nist80038d} runs very fast on processors with AES-NI and carry-less multiplication, and vectorized AES with VAES and AVX-512 pushes the core below one cycle per byte \cite{drucker2019vaes}. For constrained devices, NIST finalized the Ascon family in SP~800-232 \cite{nist800232}, standardizing Ascon-AEAD128, Ascon-Hash256, and the extendable-output functions Ascon-XOF128 and Ascon-CXOF128, all built on the Ascon design \cite{dobraunig2021ascon}; recent hardware work realizes Ascon-AEAD128 on FPGA with replay protection for Internet-of-Things nodes \cite{kurian2025ascon}. Having both standardized makes a single-architecture deployment across edge tiers practical: one construction can be provisioned with Ascon-AEAD128 on a constrained sensor and AES-256-GCM on a capable gateway. That is an architectural property of the profile mechanism, not a performance result: the Ascon profile is validated here only for functionality on an x86 host, and constrained-device measurements remain outstanding (Section~\ref{sec:limitations}). All keyed material here comes from the standardized keyed PRF KMAC256 (NIST SP~800-185), so no nonstandard assumption is needed (Section~\ref{sec:kdf}).

Bringing standardized AEAD to image ciphers is not new, and it has taken two forms. In the first, a standardized AEAD is the cipher and chaos or image structure only feeds its keying or surroundings. Al-Haj protects DICOM pixel and header data with AES-GCM together with Whirlpool hashing and ECDSA signatures \cite{alhaj2015dicom}; Chothe et al.\ key AES-GCM from multiple robust chaotic maps \cite{chothe2025authgcm}; and {\"O}zt{\"u}rk et al.\ deploy Ascon-based encryption for Internet-of-Robotic-Things imagery over MQTT, injecting chaotic values into Ascon's initialization vectors, round constants, and diffusion constants \cite{ozturk2025ascon}. These satisfy Definition~\ref{def:ae}---the last with the caveat that modifying Ascon's internals departs from the standardized primitive, whereas ARCAE keeps every primitive intact---but they treat the image as a generic byte stream, with no digest-reproducible content-aware scheduling, region-of-interest operation, or algorithm-level parallel image-domain diffusion. In the second form, a chaotic image cipher is wrapped with a separate authentication step, as in a Lorenz-driven medical-image cipher with cipher-block chaining whose integrity is checked through a transmitted Whirlpool hash \cite{janakiraman2025integrity}. That adds integrity but inherits sequential, ciphertext-chained diffusion, breaking the parallel-depth property of Theorem~\ref{thm:depth}, and a schedule seeded from a transmitted or deterministic plaintext hash also leaks plaintext equality (Definition~\ref{def:noleak}).

The novelty claim of this paper is therefore deliberately narrow. Every ingredient exists separately: standardized AEAD around images \cite{alhaj2015dicom,chothe2025authgcm}, Ascon-family primitives in IoT image pipelines \cite{ozturk2025ascon,kurian2025ascon}, butterfly-topology diffusion \cite{vidhya2020butterfly}, GPU-resident DNA transforms \cite{ulutas2025jetson,bezerra2024singlekernel}, plaintext-hash keying \cite{li2024remote,lai2024remote}, and ROI-selective medical encryption \cite{roi_sboxes2023,roi_reversible2023}. What we have not found in any prior construction is the specific integration: a standardized, unmodified AEAD core carrying all confidentiality and integrity; a content-aware schedule the receiver reproduces exactly from an AEAD-protected digest, so that no plaintext-derived value is transcript-visible; and image-domain diffusion whose per-block schedules are derived in counter form, giving algorithm-level parallelism with a proven depth bound, verified byte-identical across CPU and GPU back-ends. The contribution is the architecture and its engineering, not any new primitive.

\subsection{High-throughput, parallel, and GPU/SIMD image encryption}

Speed is now a first-class goal. On GPUs, a single-kernel parallel chaotic cipher reaches 130.8~GB/s on an RTX~3070 and 251.6~GB/s on a Tesla~V100, about 37 percent faster than AES and more than an order of magnitude faster than earlier chaotic ciphers \cite{bezerra2024singlekernel}. A GPU-accelerated batch framework pairs chaotic encryption with error-correcting coding for multi-attack resilience \cite{bahaaldin2026gpu}, and a dynamic-length private key has been used to parallelize image cryptography \cite{abufaraj2022parallelkey}. Closest in vocabulary and motivation to this paper, Huang et al.\ very recently proposed a CPU--GPU heterogeneous scheme for raster remote-sensing images combining hybrid DNA operations, content-derived controls, and cellular-automaton diffusion \cite{huang2026cpugpu}; it shares the DNA-on-GPU ambition and the digest-dependent parameterization, but, like the rest of this line, it defines its own cipher rather than composing with a standardized AEAD, so it provides neither a formal AE guarantee nor authenticated verify-before-inverse packaging, and its schedule remains bound to the custom diffusion chain. On CPUs, vectorized AES-GCM with VAES and AVX-512 lifts throughput well above scalar AES-NI \cite{drucker2019vaes}. Three points shape this paper. The fastest schemes are unauthenticated and not content-aware, so their headline speed does not compare directly with an authenticated, content-aware design. Throughput is usually quoted in MB/s across heterogeneous platforms and image sizes, which blocks a fair ranking; we therefore re-measure every baseline on one host under one harness rather than quoting figures across machines. And the sequential, bidirectional diffusion common to content-aware schemes rules out parallelism by construction (Section~\ref{sec:hpdc}).

\subsection{Region-of-interest and selective image encryption}

Selective and region-of-interest (ROI) encryption is a mature line in medical imaging, where protecting only the diagnostically sensitive region cuts cost and latency. Recent designs encrypt an ROI with chaotic S-boxes while leaving the background lighter \cite{roi_sboxes2023}, combine coupled chaotic maps with steganography for reversibly selective protection \cite{roi_reversible2023}, cascade chaotic maps with a two-dimensional Joseph traversal over the selected region \cite{roi_joseph2023}, and optimize resource use by selectively encrypting medical images under multiple chaotic systems \cite{roi_resourceopt2022}. These works establish ROI operation as a first-class capability, but they typically protect each region under a separate context or key and, being chaos-only, carry no standardized authentication; several leave the background unencrypted and so expose the region boundary~\cite{roi_sboxes2023,roi_resourceopt2022}, while others hide the region map through steganographic embedding rather than authenticated encryption~\cite{roi_reversible2023}. ARCAE keeps ROI operation (goal~G4, Section~\ref{sec:threat}) but changes its packaging: one AEAD tag covers the whole frame, the ROI geometry is hidden inside the AEAD-encrypted payload rather than announced as metadata, and no per-region key management is needed. Every pixel receives the same AEAD protection; what the ROI mode selects is where the heavier image-domain transform is applied, not how strongly the wire package is protected.

\subsection{Image protection as a parallel and heterogeneous-computing workload}\label{sec:hpdc}

Section~\ref{sec:intro} framed the deployment; what matters for positioning is which algorithmic properties decide it. Two do. The first is whether the algorithm admits parallel execution \emph{by construction} rather than by implementation effort: a cipher whose diffusion is chained through preceding ciphertext has a critical path linear in the data, and no amount of hardware removes it. The second is whether per-unit work can be produced independently, so that scheduling, batching, and placement across heterogeneous nodes remain the implementer's choice rather than being dictated by the algorithm. Counter-form scheduling addresses both: it reduces the transform's span from $\Theta(L)$ to $\Theta(\log \nb + \log B)$ (Theorem~\ref{thm:depth}) and makes every block's schedule derivable on demand from $(\Kshell,N,D,i)$, which is what permits SIMD execution, GPU thread-block mapping, batched multi-frame streaming, and region-restricted work skipping under one framed package. This places the work alongside contributions that study image ciphers for their computational structure and cost as much as their statistical behaviour~\cite{korayem2026multiple}, and privacy-preserving mechanisms for distributed IoT tiers treated as systems problems in which the protection mechanism must fit the available compute and communication budget~\cite{khacha2026federated}. The closest published comparison in this venue is the fast multiple-colour-image cipher of Alexan et al.~\cite{alexan2025multicolor}, which parallelizes across a cube of stacked images using chaotic generators and customized S-boxes and reports entropy, NPCR/UACI, SP~800-22 screening and throughput. Its reported unit of parallel execution is a multi-image cube, whereas ARCAE's theorem and eight-core experiment address dependency depth within one frame, and the construction carries no standardized authenticated-encryption framing, so a modified package is not rejected before inverse processing. ARCAE differs on both counts: the parallelism is \emph{within} a single frame, from indexed schedules that remove the ciphertext chain, and every package is authenticated by an unmodified standardized AEAD that the receiver verifies before any inverse step. We follow that line: authenticated, content-aware image protection characterized in work, span, and measured throughput across CPU cores and a GPU, with the cost of every layer reported against an AEAD-only baseline, so that a deployment can decide what to run where.

\subsection{Positioning}

Table~\ref{tab:positioning} extends the comparison from prior work along the two axes that matter here: whether a scheme carries built-in authentication anchored to a standard, and whether it is parallel at the algorithm level rather than only in implementation. Content-aware schemes that authenticate tend to run sequentially; parallel and DNA-accelerated schemes tend to drop authentication and reproducible keying. The proposed cipher aims for the cell none of them fill: standardized AEAD security, reproducible content-aware keying, and algorithm-level parallelism in one construction.

\begin{table*}[tp]
\centering
\footnotesize
\caption{Closest related schemes positioned by mechanism, authentication, reproducible content-aware keying, and parallelism. Speed classes are as reported by the original papers on heterogeneous platforms and are \emph{not} directly comparable with one another; the two bottom rows are measured under this paper's shared harness (Section~\ref{sec:results}). A scheme is credited with content-aware keying only when the plaintext-derived schedule is both reproducible at the receiver and free of transcript-visible plaintext derivatives (Definitions~\ref{def:rep} and~\ref{def:noleak}).}
\label{tab:positioning}
\setlength{\tabcolsep}{3.5pt}
\begin{tabular}{@{}>{\raggedright\arraybackslash}p{0.11\linewidth} >{\raggedright\arraybackslash}p{0.19\linewidth} >{\raggedright\arraybackslash}p{0.08\linewidth} >{\raggedright\arraybackslash}p{0.12\linewidth} >{\raggedright\arraybackslash}p{0.11\linewidth} >{\raggedright\arraybackslash}p{0.13\linewidth}@{}}
\toprule
Study & Core mechanism & Auth. & \makecell[l]{Repro.\ content-\\awareness} & \makecell[l]{Alg.-level\\parallelism} & \makecell[l]{Reported\\speed class} \\
\midrule
\cite{paralleldna2023} & parallel multi-lane chaos + DNA coding & No & No & Partial & High (reported) \\
\cite{fastdna2024} & multi-chaotic DNA color pipeline & No & No & Partial & High (reported) \\
\cite{niu2024fourd} & improved 4D chaos + DNA evolutionary ops & No & No & No & Not reported \\
\cite{hels2024} & 2D-HELS map + RNA-style ops & No & No & No & Not reported \\
\cite{zigzag2025} & 2D hyperchaos + DNA-Zigzag encoding & No & No & No & Not reported \\
\cite{qiu2025dnasbox} & hyperchaotic dynamic DNAS-box & No & No & No & Not reported \\
\cite{du2024crossfeedback} & cross-feedback chained DNA rules & No & No & No & Not reported \\
\cite{yang2025eightbase} & eight-base DNA + extended Zigzag & No & No & No & Not reported \\
\cite{vidhya2020butterfly} & chaotic keystream + butterfly-network diffusion & No & No & Partial & Not reported \\
\cite{alexan2025multicolor} & multi-image cube + chaos + custom S-boxes & No & No & Yes & High (reported) \\
\cite{bezerra2024singlekernel} & single-kernel GPU chaotic cipher & No & No & Yes & GB/s (GPU) \\
\cite{bahaaldin2026gpu} & GPU batch chaos + error-correcting coding & No & No & Yes & GB/s (GPU) \\
\cite{ulutas2025jetson} & memristor hyperchaos + DNA + Trivium/3DES & No & No & Yes (GPU) & MB/s (Jetson) \\
\cite{huang2026cpugpu} & CPU--GPU DNA ops + cellular-automaton diffusion & No & No & Yes (GPU) & High (reported) \\
\cite{janakiraman2025integrity} & Lorenz CBC cipher + transmitted Whirlpool hash & Yes (hash) & No & No & MB/s (FPGA) \\
\cite{alhaj2015dicom} & AES-GCM + Whirlpool + ECDSA on DICOM & Yes (AEAD) & No & No & Not reported \\
\cite{chothe2025authgcm} & multi-chaotic keying $\rightarrow$ AES-GCM & Yes (AEAD) & No & No & Not reported \\
\cite{ozturk2025ascon} & Ascon with chaotic IV/RC/LC, IoRT, MQTT & Yes (AEAD$^{*}$) & No & No & MB/s (R.\ Pi) \\
Our prior sequential design & HMAC-SHA-256 + 2D-LSCM + DNA, serial diffusion & Yes & Yes & No & $\approx$2.0 MB/s \\
\textbf{Proposed} & \textbf{unmodified AEAD core + KMAC256-scheduled DNA shell + butterfly} & \textbf{Yes (AEAD)} & \textbf{Yes} & \textbf{Yes} & $\approx$64 MB/s (CPU) \\
\bottomrule
\end{tabular}\\[3pt]
{\footnotesize $^{*}$Injects chaotic values into Ascon's initialization vector, round constants, and diffusion constants, so the primitive is no longer the standardized Ascon-AEAD128; ARCAE keeps every primitive unmodified.}
\end{table*}

\noindent\textbf{The gap, in formal terms.} Read against the goals of Section~\ref{sec:security}, Table~\ref{tab:positioning} splits the field in two. The fast camp of chaotic, DNA, and GPU image ciphers wins parallelism and speed but lacks standardized authenticated encryption (Definition~\ref{def:ae}) and reproducible content-awareness without leakage (Definitions~\ref{def:rep} and~\ref{def:noleak}). The authenticated camp meets Definition~\ref{def:ae} but keeps sequential, ciphertext-chained diffusion, which violates Theorem~\ref{thm:depth}, and it usually seeds its schedule from the plaintext, which conflicts with Definition~\ref{def:noleak}. Among the constructions surveyed in Table~\ref{tab:positioning} we found none that jointly provides all four. Proposition~\ref{prop:repnoleak} makes the recurring failure precise: transmitting a raw, deterministic plaintext digest as the schedule seed, the common pattern in plaintext-related designs, leaks plaintext equality on the wire and so cannot meet Definition~\ref{def:noleak}; the seed must instead be confined to the authenticated-encrypted payload, as here, or masked under an independent secret-keyed, nonce-fresh derivation. Confining the digest takes the seed off the wire, and that is what lets counter-form parallel diffusion coexist with reproducible content-awareness. Section~\ref{sec:scheme} builds the construction that closes the gap.

\section{Threat Model and Design Goals}\label{sec:threat}

\subsection{Adversary and scope}

We assume an adversary who submits chosen plaintexts and chosen ciphertexts, observes the framed package (profile identifier, nonce, associated data, ciphertext, and tag), and modifies any field. Replay of an unmodified earlier package is outside the evaluated scope: AEAD accepts it by construction, and stateful rejection is a deployment-layer requirement that this work does not implement or measure. The adversary does not control the secret key or the random-number source. In scope are confidentiality of the pixel content, integrity of the whole package, detection of tampering, and empirical resistance to image-domain differential patterns through content-aware keying; formal confidentiality and integrity come from the AEAD core. Out of scope are side-channel leakage from a specific hardware build (constant-time considerations are noted as future work in Section~\ref{sec:conclusion}, and we claim no leakage-free implementation), traffic analysis of package sizes, and denial of service. We model chosen-ciphertext access at the package level: the adversary may hand the receiver any modified package, but the receiver runs AEAD verification first and releases no inverse-shell output unless the tag is valid, so malformed packages are rejected before any image-domain inverse operation.

\subsection{Design goals}

\textbf{G1:} confidentiality and integrity inherited from a standardized AEAD core, not from the image-domain shell. \textbf{G2:} content-aware keying the receiver can reproduce exactly, without revealing plaintext equality. \textbf{G3:} algorithm-level parallelism, so the cipher scales on SIMD and GPU hardware rather than on implementation tricks alone. \textbf{G4:} region-of-interest-selective operation for sensitive imagery. \textbf{G5:} performance reported as measured throughput under one shared harness, with explicit scaling to large frames. We do not report cycles per byte: the harness records wall-clock time, and converting it with a nominal clock frequency would be an inference rather than a measurement.

\subsection{When the image-domain shell is justified}\label{sec:rationale}

One objection decides the role of the shell, so we answer it directly, and we begin from the strongest form of the objection rather than a weakened one. A standardized AEAD primitive already encrypts and authenticates the complete frame as a single byte stream, under one nonce and one tag; every pixel, inside or outside any region of interest, receives the same formal confidentiality and integrity guarantee. The shell is \emph{not} a second confidentiality layer, it does not strengthen, replace, or formally amplify that guarantee (goal~G1), and it is not free: in our own harness the AEAD-only container reaches between $5.7\times$ and $46\times$ the throughput of the full construction on eight cores, and between $25\times$ and $127\times$ on a single core, the gap narrowing as the image grows; at $2048^2$ it is $396.8$~MB/s against $70.1$ and $15.8$~MB/s (Table~\ref{tab:runtime_size}). An application that needs nothing beyond confidentiality and integrity of whole frames should therefore use the AEAD core alone, and this paper measures exactly that configuration as a first-class baseline (profile P2, Section~\ref{sec:setup}). ARCAE version~2 always applies the shell: Algorithms~\ref{alg:enc} and~\ref{alg:dec} and Definition~\ref{def:ae} admit no shell-disabled wire configuration, and the reference decoder refuses one. AEAD alone is a separate deployment choice and the experimental baseline of this paper, not an ARCAE~v2 package. The shell must therefore justify its cost through functions a byte-stream AEAD does not provide. The target edge pipelines consume two such functions, and we bound what the shell does \emph{not} provide immediately afterwards.

\emph{(i) ROI-selective processing intensity under a single framed package.} The shell concentrates its heavier image-domain work, the per-block permutation \emph{and, under the indexed derivation, the generation of that block's permutation schedule}, inside a region of interest whose geometry travels inside the AEAD-encrypted payload as a fixed-length block bitmap (Section~\ref{sec:order}), while one tag authenticates the whole frame and the AEAD core protects every transmitted byte uniformly. The ROI mechanism is therefore not a confidentiality gradient on the wire; what it buys is compute scaling (Section~\ref{sec:results} reports the measured savings, including on the real BraTS tumour masks). Region boundaries and sizes are not exposed, and no per-region key or nonce management is introduced.

\emph{(ii) Reproducible digest-conditioned scheduling without plaintext-relation leakage.} The per-image, digest-derived schedule makes each frame's \emph{image-domain transform} depend on its own content, yet remain exactly reproducible at the receiver once the tag verifies, while the AEAD-protected digest keeps plaintext equality off the wire (Definitions~\ref{def:rep} and~\ref{def:noleak}). We are careful about what this is not: an AEAD ciphertext and tag already depend on every message byte, so the claim is not that a standardized AEAD lacks content binding in the cryptographic sense. The claim is narrower and is about the image-domain layer: a plain AEAD stream exposes no reproducible, content-derived \emph{transform} of the image, and it is that transform which supplies the per-image schedule uniqueness and the image-domain differential behaviour (NPCR, UACI) by which the DNA-cipher literature is measured. A deployment that does not need an image-domain transform gains nothing here.

Two boundaries are equally important, and we state them here rather than in fine print. First, the shell is \emph{not} a nonce-misuse defense. If a fielded implementation repeats a (key, nonce) pair, GCM authenticity can fail catastrophically and deterministic encryption exposes plaintext equality regardless of the shell; the correct tool for misuse concerns is a nonce-misuse-resistant standardized mode such as AES-GCM-SIV, and deployments that cannot guarantee nonce discipline should select one. We therefore make no misuse-mitigation claim; the image-statistical evaluation of Section~\ref{sec:results} characterizes $\Cshell$ only through image-domain transform diagnostics, and Theorem~\ref{thm:inherit} says nothing about it. Second, an unauthenticated loss-tolerant variant of the shell exists in the harness, but it deliberately waives this paper's security goals, so it is described only as an informative, non-adversarial channel experiment in the harness and plays no role in the security narrative; channel loss in adversarial settings is properly handled by authenticated chunking, erasure coding, or retransmission below the cipher.

Counter-form scheduling and butterfly mixing are not themselves functions that AEAD lacks, AES-GCM is already parallel, but they are what make the image-domain layer affordable at frame rate (goal~G3, Theorem~\ref{thm:depth}): they remove the serial ciphertext chain that priced earlier content-aware designs out of edge deployment, and the indexed derivation additionally lets ROI operation skip schedule generation outside the region. The ablation in Section~\ref{sec:results} separates the contributions: removing the shell leaves the AEAD byte-stream security intact but removes the image-domain functions, removing the global mixing leaves the image-domain statistics unchanged on these datasets, and serializing the diffusion costs the parallel throughput while gaining nothing statistically.

\subsection{Encryption and decryption order}\label{sec:order}

The sender applies the shell to the plaintext first, then wraps the result with the AEAD core, so the digest and the shell output are both protected:

\begin{enumerate}
\item Compute the plaintext digest $D = \mathrm{SHA\text{-}256}(P)$.
\item Derive the shell schedule from $(\Kshell, N, D, i)$ through the standardized KMAC256 derivation (Section~\ref{sec:kdf}), where $i$ is the block index.
\item Apply the counter-form shell: $\Cshell = \mathrm{ShellEnc}(P)$.
\item AEAD-encrypt the private payload: $(\CAEAD, T) = \mathrm{AEAD.Enc}_{\KAEAD}(N, \mathit{AD}, D \concat G_{\mathrm{ROI}}(m,\rho) \concat \Cshell)$, where $G_{\mathrm{ROI}}$ is the canonical fixed-length region bitmap of Section~\ref{sec:algs}.
\item Transmit the package $\pkgtuple$.
\end{enumerate}

Decryption reverses this and authenticates before any inverse shell step:

\begin{enumerate}
\item Verify and decrypt the AEAD package; reject on tag failure.
\item Recover $D \concat G_{\mathrm{ROI}}(m,\rho) \concat \Cshell$ and validate the authenticated dimensions, $\nb$, mixing flag and region encoding before deriving anything.
\item Derive the shell schedule from $(\Kshell, N, D)$.
\item Apply the inverse shell to recover $P$.
\item Recompute $\mathrm{SHA\text{-}256}(P)$ and return $P$ only if it equals the recovered $D$.
\end{enumerate}

No inverse shell operation runs before authentication succeeds, so the API releases no plaintext before successful tag verification. It therefore avoids the release-of-unverified-plaintext interface considered in RUP analyses~\cite{andreeva2014rup}; we make no comparative claim against decrypt-then-check. The final digest comparison is not the primary authentication, which the AEAD tag already provides; it is a mandatory consistency check that catches implementation faults or a schedule mismatch after AEAD verification, and Algorithm~\ref{alg:dec} and Definition~\ref{def:arcae} both make acceptance conditional on it.

\subsection{Digest confidentiality}

The shell needs $D$, and the receiver does not yet hold $P$, so $D$ travels in the package. The digest $D$ is not treated as a secret key; however, exposing it would reveal equality of identical plaintexts and would let external observers link repeated images. Therefore $D$ is carried inside the AEAD-encrypted payload, not as associated data. Under nonce uniqueness, the raw digest is not visible in the transmitted header, so plaintext equality is not directly exposed through a repeated digest field. Associated data carries only the metadata needed to parse and route the package: image dimensions, channel count, the block count $n_b$, the mixing flag, and, in deployment, a format-version tag and a monotone sequence number for freshness (the canonical encoding is given in Section~\ref{sec:algs}). The nonce $N$ is not duplicated inside $\mathit{AD}$: it is transmitted as its own package field and enters the AEAD through its dedicated nonce input. The semantic tuple therefore contains exactly one nonce field; this specification canonically encodes $\mathit{AD}$ and $G_{\mathrm{ROI}}$, while the outer serialisation of the tuple is a deployment choice. Region-of-interest geometry is \emph{not} placed in associated data, because that would leak the location and size of the sensitive region on the wire; instead it is carried inside the AEAD-encrypted payload, padded to a fixed length so the package size does not leak ROI complexity, and recovered only after verification. We call the object on the wire the \emph{framed package}, and use that name throughout, including in Figures~\ref{fig:encryption_process} and~\ref{fig:decryption_process}: framing is what supplies the field boundaries, and the authenticated profile inside $\mathit{AD}$ must equal the profile the receiver selected. The framed package is a tuple of named fields rather than a byte string: the specification fixes which fields travel and what each is bound to, and leaves the choice of serialization---length-prefixed, TLV, or a fixed header---to the deployment, subject only to the requirement that the encoding be unambiguous so that a receiver recovers exactly the tuple the sender formed. The AEAD-protected payload, by contrast, is a genuine byte string, because it is the input the AEAD core consumes; it is parseable without a length field because $D$ is 32 bytes and $G_{\mathrm{ROI}}$ is padded to a fixed length. The two therefore have the form
\[
\begin{aligned}
\text{package} &= \pkgtuple,\\
\text{AEAD plaintext} &= D \concat G_{\mathrm{ROI}}(m,\rho) \concat \Cshell,
\end{aligned}
\]
so the digest $D$, the region-of-interest geometry $G_{\mathrm{ROI}}$, and the shell output $\Cshell$ are encrypted and authenticated together, while $\mathit{AD}$ carries only the metadata above. The receiver parses $\Cshell$ only after AEAD verification, using the authenticated dimensions and channel count carried in $\mathit{AD}$ and the ROI geometry recovered from the decrypted payload.

\subsection{Key generation}\label{sec:keygen}

The master key $K$ is 32 bytes drawn uniformly at random from an approved cryptographic random bit generator, as specified in NIST SP~800-133 Rev.~2 \cite{nist800133}, and is used for no other purpose. A 256-bit container does not by itself carry 256 bits of entropy, so the $2^{256}$ key-space figure quoted elsewhere is conditional on this generation rule. A password or passphrase is not a master key: deriving one requires a password-based key-derivation function with deliberate cost parameters, which is outside this specification. Deployments should bind a key identifier to $K$ for receiver-side lookup and rotation; if used, the identifier must either be authenticated in $\mathit{AD}$ or supplied by a trusted outer routing layer, since an attacker-chosen identifier would steer decryption to the wrong key. The key itself should be rotated on the schedule the nonce budget requires, and the identifier reissued with it.

\subsection{Nonce and replay policy}\label{sec:nonce}

Nonce uniqueness is mandatory. The nonce length is profile-dependent: $N$ is 96 bits in the AES-256-GCM profile and 128 bits in the Ascon-AEAD128 profile. For AES-256-GCM the 96-bit nonce is the concatenation of a 32-bit session identifier $\mathit{sid}$ and a 64-bit per-image counter $\mathit{ctr}$, both big-endian, the counter starting at zero and incrementing by one per encryption:
\[N_{\mathrm{GCM}} = \underbrace{\mathit{sid}}_{4\text{ bytes}} \concat \underbrace{\mathit{ctr}}_{8\text{ bytes}}.\]
Ascon-AEAD128 takes a 128-bit nonce, so the same twelve bytes are placed in the leading position and the remaining four bytes are set to zero:
\[N_{\mathrm{Ascon}} = \mathit{sid} \concat \mathit{ctr} \concat \texttt{0x00000000}.\]
The trailing bytes are a constant, so the map from $(\mathit{sid},\mathit{ctr})$ to $N$ is injective in both profiles and uniqueness of the pair gives uniqueness of the nonce. Reserving them as a constant rather than spending them, on a device identifier for instance, keeps a single nonce rule across profiles and leaves the field available to a later construction version, which would take a new version tag in $\mathit{AD}$. A sender must allocate counter values atomically, must persist the counter before releasing the package so that a crash cannot replay a value, and must take a fresh session identifier on restart when persistence cannot be guaranteed. Distinct senders under one key must take distinct session identifiers, since uniqueness is required across the whole key, not per device. Random selection alone does not guarantee distinctness, so the identifier must be assigned: either administratively, from a registry maintained by whoever provisions the key, or structurally, by embedding a device serial that the deployment already guarantees unique. If neither is available, the deployment must fall back to one sender per key. Encryption must stop and the key must be rotated before the counter wraps.

We do not recommend random nonces for the GCM profile. Collision monitoring cannot repair a repeat after it has been used, and a random 96-bit nonce carries a birthday bound that a high-rate edge deployment can reach: at $2^{32}$ images under one key the collision probability is already about $2^{-33}$. The deterministic construction above has no such bound and is the specified policy. The tag authenticates each message but does not by itself prevent replay; replay resistance holds only when the monotone sequence number, timestamp, or frame identifier is authenticated as associated data and checked for freshness by the receiver.

\section{Proposed Scheme}\label{sec:scheme}

This section specifies the construction one layer at a time: the AEAD core and profiles, the domain-separated key schedule, the counter-form shell, the global mixing pass, and the encryption and decryption algorithms.

\subsection{AEAD core and profiles}

The core is a standardized AEAD in one of two profiles. The AES-256-GCM profile \cite{nist80038d} targets AES-NI and VAES-capable CPU platforms and high-throughput server deployments, where it reaches gigabyte-per-second throughput. The Ascon-AEAD128 profile \cite{nist800232} targets constrained and IoT devices. Every Ascon figure in this paper comes from an unoptimized reference implementation on the x86 host of Online Resource~1, Table~\suptab{setup}: the profile is functionally verified, including byte-exact round trips and tamper rejection, but no constrained-device measurement is claimed. Both authenticate the payload together with the associated data and emit a tag $T$. Table~\ref{tab:profiles} summarizes the two profiles. The plaintext digest $D=\mathrm{SHA\text{-}256}(P)$ is computed with SHA-256 in both profiles, for interoperability across the AES-GCM and Ascon tiers and because SHA-256 hardware is near-universal. Version~2 fixes this choice: the digest function is not profile-dependent, and no alternative is admitted. Substituting Ascon-Hash256 so that a constrained node ships a single primitive family would let a sender and a receiver following different rules agree on the AEAD tag and still disagree on the final digest comparison, so it would have to be a distinct profile with its own identifier bound into the associated data and the key split, and its own test vector. That is left to future work.

\begin{table*}[tp]
\centering
\footnotesize
\caption{Deployment profiles of the proposed architecture.}
\label{tab:profiles}
\begin{tabular}{llll}
\toprule
Profile & Target platform & Security basis & Expected throughput class \\
\midrule
AES-256-GCM   & AES-NI / VAES CPUs          & NIST SP~800-38D & GB/s on suitable platforms \\
Ascon-AEAD128 & constrained and IoT devices & NIST SP~800-232 & lightweight AEAD \\
\bottomrule
\end{tabular}
\end{table*}

\subsection{Key schedule and domain-separated KMAC256 derivation}\label{sec:kdf}

The master key $K$ is separated into independent subkeys by a standardized keyed-derivation call, and all shell scheduling material is derived by the same primitive. NIST SP~800-185~\cite{sp800185} specifies $\mathrm{KMAC256}(K, X, L, S)$, with the output length $L$ in \emph{bits} and preceding the customization string $S$. Every length in this construction is a byte count, so we define the byte-oriented wrapper $\mathrm{KMAC}(K, X, S, \ell) := \mathrm{KMAC256}(K, X, 8\ell, S)$ and use it throughout; the reordering and the unit are ours, not the standard's, and the primitive invoked is unmodified KMAC256, which SP~800-185 specifies as both a MAC and a pseudorandom function. KMAC supports arbitrary-length output. KMAC is a \emph{standardized keyed pseudorandom function} built on cSHAKE, so no nonstandard secret-prefix-XOF assumption is required anywhere in the construction (Section~\ref{sec:security}). Domain separation is carried entirely by the customization string; all message fields are fixed-length once the profile is fixed ($N$ 12 or 16 bytes by profile, $D$ 32 bytes, the block index 4 bytes big-endian), so every encoding is injective. Because the AEAD key length depends on the selected deployment profile, we define
\[
L_{\mathrm{AEAD}} = \begin{cases} 32, & \text{AES-256-GCM profile},\\ 16, & \text{Ascon-AEAD128 profile}. \end{cases}
\]
The subkeys are derived as
\begin{equation}
\label{eq:kdf}
\begin{aligned}
\KAEAD \concat \Kshell = \mathrm{KMAC}\big(&K,\ \profile,\\
&\text{\ttfamily ARCAE-v2-key-split},\\
&L_{\mathrm{AEAD}}+32\big),
\end{aligned}
\end{equation}
where the first $L_{\mathrm{AEAD}}$ bytes form the AEAD key and the next 32 bytes form the shell key, and \profile{} is the fixed public label \texttt{"AES-256-GCM"} or \texttt{"Ascon-AEAD128"}. Equations~\eqref{eq:kdf} and~\eqref{eq:streams} are normative: $\mathrm{KMAC}(\mathit{key},X,S,\ell)$ denotes KMAC256 of NIST SP~800-185 with $\mathit{key}$ as the KMAC key, $X$ as the message, $S$ as the customisation string and $\ell$ the output length in bytes. Every definition, algorithm, figure and test vector in this paper uses that interface with the versioned labels shown; where a figure abbreviates the arguments for space, these two equations govern. KMAC256 provides 256-bit claimed security strength against generic attacks.

All per-image scheduling material is derived over the context $\mathit{ctx} = N \concat D$, where $D=\mathrm{SHA\text{-}256}(P)$. Block $i$'s material comes from \emph{independent keyed calls carrying the block index}:
\begin{equation}
\label{eq:streams}
\small
\begin{aligned}
\mathit{KS}_i &= \mathrm{KMAC}(\Kshell,\ \mathit{ctx}\concat i,\ \text{\ttfamily ARCAE-v2-ks},\ B),\\
\mathit{MK}_i &= \mathrm{KMAC}(\Kshell,\ \mathit{ctx}\concat i,\ \text{\ttfamily ARCAE-v2-xmask},\ B),\\
\mathit{PK}_i &= \mathrm{KMAC}(\Kshell,\ \mathit{ctx}\concat i,\ \text{\ttfamily ARCAE-v2-perm},\ 4B),
\end{aligned}
\end{equation}
with $B=\lceil L/\nb\rceil$ the block length, and the per-round mixing controls come from two per-image calls, $a = \mathrm{KMAC}(\Kshell, \mathit{ctx}, \text{\ttfamily ARCAE-v2-arot}, R)$ and $Z = \mathrm{KMAC}(\Kshell, \mathit{ctx}, \text{\ttfamily ARCAE-v2-zmask}, R B)$ (Section~\ref{sec:mixing_spec}). Block $i$'s schedule, and the global schedule that the receiver must reproduce, are
\begin{equation}
\label{eq:slice}
\begin{aligned}
S_i &= \big(\mathit{KS}_i,\; \mathit{MK}_i,\; \mathit{PK}_i \text{ if } \rho_i=1\big),\\
S &= \big(S_0,\dots,S_{\nb-1},\; a,\; Z\big),
\end{aligned}
\end{equation}
and the \emph{counter-form property} now holds for generation as well as use: any worker derives any block's schedule directly from $(\Kshell, N, D, i)$, with no global stream to squeeze or skip and no dependence on any other block's data or output. This is what allows region-of-interest operation to skip not only the permutation but also the derivation of $\mathit{PK}_i$ outside the region (Section~\ref{sec:results}), and it is the form that maps directly onto a device-side derivation kernel. The total schedule material is $6\nb B + R(B{+}1)$ bytes in full-frame operation (the maximum; region mode derives $\mathit{PK}_i$ only for flagged blocks), about six times the image, a constant-factor cost that the complexity and memory analyses account for explicitly (Sections~\ref{sec:complexity} and~\ref{sec:results}). Including the profile string in the key split separates the AES-GCM and Ascon instantiations, while $N$ and $D$ make every per-image schedule unique.

\emph{Security level.} KMAC256 is used for every secret-keyed derivation, which NIST SP~800-185 credits with 256-bit claimed security strength against generic attacks, so the derivation layer does not cap the AES-256-GCM profile's key level; the composed authenticated-encryption level is that of the selected AEAD (the AES-256 class with 128-bit tags, or Ascon-AEAD128's 128-bit class).

Table~\ref{tab:kmaccalls} lists every KMAC256 invocation in the construction in full, and is the normative statement of the derivation interface. The master key is expanded once through a domain-separated call to obtain independent AEAD and shell subkeys. The AEAD subkey is used only by the standardized AEAD core. The shell subkey then keys five further call types, $3\nb+2$ calls in all: three per block, each carrying the four-byte big-endian block index in its message, and two per image for the round rotations and round masks. No block reads a slice of a shared stream; every per-block value comes from its own indexed call, which is what makes any block's schedule derivable on demand without producing the others. This design separates the AES-GCM and Ascon profiles, preserves reproducibility at the receiver, and keeps every block's transform independent for SIMD or GPU execution.

\begin{table*}[tp]
\centering
\footnotesize
\setlength{\tabcolsep}{4pt}
\caption{Every KMAC256 invocation in the construction, written in the byte-oriented notation $\mathrm{KMAC}(\mathit{key},X,S,\ell)$ of Section~\ref{sec:kdf}, a local wrapper over the NIST SP~800-185 interface $\mathrm{KMAC256}(K,X,L,S)$ with $L=8\ell$ bits: $\mathit{key}$ is the KMAC key, $X$ the message, $S$ the customisation string and $\ell$ the output length in bytes. The secret key is always supplied as the key argument and never concatenated into the message. The first three shell rows are per block and carry the four-byte big-endian block index; the permutation-key row is invoked only for blocks whose region flag $\rho_i$ is set, so in region mode fewer calls run. The last two rows are per image. The total schedule size $6\nb B + R(B{+}1)$ quoted elsewhere is therefore the full-frame maximum, attained when every block is flagged. This table is the normative interface, and Equations~\eqref{eq:kdf} and~\eqref{eq:streams} state the same calls; Algorithms~\ref{alg:enc} and~\ref{alg:dec} and every normative v2 test vector of Online Resource~1, Table~\suptab{testvectors} use it unchanged (TV6 is a legacy v1 regression case and is excluded).}
\label{tab:kmaccalls}
\begin{tabular}{lllll}
\toprule
Purpose & KMAC key & Message $X$ & Customisation $S$ & Output (bytes) \\
\midrule
Key split & $K$ & \profile & \texttt{ARCAE-v2-key-split} & $L_{\mathrm{AEAD}}{+}32$ \\
Substitution keys $\mathit{KS}_i$ & $\Kshell$ & $N\concat D\concat \mathrm{I2OSP}(i,4)$ & \texttt{ARCAE-v2-ks} & $B$ \\
XOR masks $\mathit{MK}_i$ & $\Kshell$ & $N\concat D\concat \mathrm{I2OSP}(i,4)$ & \texttt{ARCAE-v2-xmask} & $B$ \\
Permutation keys $\mathit{PK}_i$ (only when $\rho_i{=}1$) & $\Kshell$ & $N\concat D\concat \mathrm{I2OSP}(i,4)$ & \texttt{ARCAE-v2-perm} & $4B$ \\
Round rotations $a$ & $\Kshell$ & $N\concat D$ & \texttt{ARCAE-v2-arot} & $R$ \\
Round masks $Z$ & $\Kshell$ & $N\concat D$ & \texttt{ARCAE-v2-zmask} & $RB$ \\
\bottomrule
\end{tabular}
\end{table*}

\subsection{Counter-form shell}\label{sec:shell_spec}

The shell processes the image as a flat byte stream in $\nb$ fixed-size blocks. RGB frames are flattened in raster order over $(H, W, C)$, so all channels share one stream; grayscale slices flatten identically with $C=1$. Block $i$ is transformed under the schedule slice $S_i$ of Equation~\eqref{eq:slice}, with no dependence on any other block's data or output, so the whole stage is data-parallel.

\emph{Keyed byte substitution (DNA coding) and post-substitution mask.} The first stage is a per-byte keyed bijection realized through DNA coding, followed by a keyed XOR mask. The substitution key byte $\mathit{KS}_i[t]$ for byte position $t$ packs three fields: an encode-rule index $e\in\{0,\dots,7\}$ (bits 0--2), a decode-rule index $d\in\{0,\dots,7\}$ (bits 3--5), and an addition operand $o\in\{0,\dots,3\}$ (bits 6--7). A byte $x$ is split into four 2-bit symbols, each symbol is mapped to a base by DNA encoding rule $e$ (the eight Watson--Crick-consistent assignments, listed as permutations of $(0,1,2,3)$: $0123$, $0213$, $1032$, $2031$, $1302$, $2301$, $3120$, $3210$), each base is shifted by $o$ modulo 4 (DNA addition), and the result is mapped back to symbols by the inverse of rule $d$; the four output symbols re-pack into the output byte, and the mask byte $\mathit{MK}_i[t]$ is XORed in. The stage is precomputed once as a $256\times256$ lookup table $\mathrm{Sub}[k,x]$ together with its inverse, so the transform of byte $t$ is $y = \mathrm{Sub}[\mathit{KS}[t],x] \oplus \mathit{MK}[t]$.

We state the family sizes exactly, correcting an overcount in an earlier version of this manuscript. Although there are $8\times8\times4=256$ parameter triples $(e,d,o)$, the composite DNA map applies one and the same 2-bit substitution to all four symbol positions, and only \textbf{24 distinct} such substitutions arise: 8 of them occur under 16 triples each and 16 under 8 triples each, so a uniformly random key byte selects among 24 functions non-uniformly. In equivalent terms, the DNA stage alone is a small \emph{keyed quaternary substitution}. This is precisely why the XOR mask is part of the stage: without it, a constant plaintext region can take at most 24 distinct output byte values, and we measure exactly that failure, a constant black frame leaves only $2.0$ bits of residual byte entropy under the substitution alone, versus $7.997$ bits for the full substitution-plus-mask stage (Section~\ref{sec:results}). With the mask, the composite per-byte bijection family has 1{,}536 distinct members, and, more importantly, the mask byte alone already randomizes flat regions. Both table lookup and XOR vectorize across SIMD lanes and are laid out for coalesced GPU memory access (not confirmed by a profiler); the DNA vocabulary names the construction recipe of the table, not a separate algebra.

\emph{Padding.} After substitution, the stream is zero-padded from $L$ to $\nb B$ bytes with $B=\lceil L/\nb\rceil$. Padded bytes enter the permutation and mixing stages, travel inside the AEAD-protected payload, and are discarded after inverse mixing and inverse permutation using the byte length recovered from the authenticated dimensions in $\mathit{AD}$. The shell is therefore an \emph{injective, deterministic encoding} of $L$ bytes into $\nb B$ bytes rather than a length-preserving bijection; Theorem~\ref{thm:inherit} is stated accordingly, the package length reveals only $\lceil L/\nb\rceil \nb$, which is computable from the public dimensions already carried in $\mathit{AD}$, and the length check of Algorithm~\ref{alg:dec} enforces $|\Cshell| = \nb B$ exactly before any inverse step.

\emph{Per-block permutation.} The permutation $\pi_i$ is realized as a \emph{stable argsort} of a per-element composite key: the $w=4$ schedule bytes per element form the 32-bit sort key $\mathit{PK}_i[t]$ (little-endian), and $\pi_i$ orders the positions $t=0,\dots,B-1$ by the composite integer $\mathit{PK}_i[t]\cdot B + t$, held in a 64-bit signed integer, which appends the position index $t$ as a deterministic tie-breaker. The composite values are pairwise distinct \emph{by construction}, whatever the key bytes, so no tie-breaking ambiguity can arise across back-ends whose native sorts differ; this is exactly what makes the CPU and GPU permutations byte-identical (Section~\ref{sec:gpu_results}), and it also means permutation-key collisions cannot occur at the composite level (equal 32-bit keys simply fall back to position order within the colliding group). Per block, the schedule material is $B$ substitution-key bytes, $B$ mask bytes, and $4B$ permutation-key bytes plus the shared per-round controls, the per-image total of Section~\ref{sec:kdf} ($6\nb B + R(B{+}1)$ bytes).

\emph{Relation to the chaos--DNA family.} The shell descends from the chaos--DNA family of image ciphers, but every schedule value here---the substitution keys, the permutation keys, the mixing rotations, and the masks---is derived deterministically from a standardized keyed pseudorandom function rather than by iterating a floating-point chaotic map, and the construction contains no chaotic recurrence anywhere. This is a deliberate choice, not an omission: a concrete chaotic map, such as the logistic or 2D-LSCM maps used in our prior sequential design, produces platform-dependent floating-point trajectories, which would break the exact cross-platform reproducibility that Definition~\ref{def:rep} requires and that the byte-exact CPU/GPU equivalence of Section~\ref{sec:gpu_results} is built on. A standardized keyed PRF fills the same role, a keyed, high-diffusion pseudorandom source driving the DNA-domain confusion and diffusion, while remaining bit-exact on every platform. We therefore name the layer a \emph{content-keyed DNA shell} and avoid the word ``chaos'' in describing it.

\subsection{Global mixing pass}\label{sec:mixing_spec}

The global mixing pass is enabled by default; a no-mixing variant is evaluated only as an ablation to isolate its contribution. Because digest-dependent scheduling already provides the global plaintext-sensitivity mechanism, the security analysis of Section~\ref{sec:security} does not rely on the pass. The mixing pass is an invertible butterfly over $\nb$ blocks, run for $R=\lceil \log_2 \nb \rceil$ rounds. In round $r$, the block $i$ whose bit $r$ is clear is paired with the partner
\begin{equation}
j = i \oplus 2^{r},
\label{eq:partner}
\end{equation}
and every disjoint pair $\{i,j\}$ is updated in parallel by a two-step keyed mix that is a bijection on the pair, where $X_i$ denotes the contents of block $i$ and $Y_i, Y_j$ the mixed outputs:
\begin{align}
Y_i &= X_i \oplus G(X_j;\, a_r, Z_r), \label{eq:mix1}\\
Y_j &= X_j \oplus G(Y_i;\, a_r, Z_r). \label{eq:mix2}
\end{align}
The function $G$ is instantiated as $G(X;\, a_r, Z_r) = \mathrm{RotL}_{\mathrm{byte}}(X, a_r) \oplus Z_r$, where $\mathrm{RotL}_{\mathrm{byte}}$ denotes a cyclic byte-position rotation of the block by $a_r$ positions (taken modulo $B$; $a_r$ is a single derived byte, so for $B > 256$ only rotations $0$--$255$ occur, a deliberate constant-size control rather than a uniform draw over all $B$ rotations) and $Z_r$ is the round mask of one block length; the rotation amounts $a_r$ and masks $Z_r$ are the per-round controls of Section~\ref{sec:kdf}, shared by all pairs of round $r$. We describe the pass for what it is: each round applies a keyed \emph{affine} diffuser over $\mathrm{GF}(2)$ (rotation and XOR are linear) after the nonlinear substitution stage; it is a diffusion layer, not a set of independent nonlinear round functions. Sharing $(a_r, Z_r)$ across the pairs of a round is a deliberate memory trade: per-pair controls would multiply the mask material by $\nb/2$ per round, whereas the shared design keeps total schedule material linear in $L$; a per-pair variant is a straightforward extension that we have not evaluated. The pair update remains invertible regardless of this particular choice of $G$, because Equations~\eqref{eq:mix1}--\eqref{eq:mix2} form a Feistel-style transformation on the block pair: given $(Y_i, Y_j)$ the receiver recovers $X_j = Y_j \oplus G(Y_i;\, a_r, Z_r)$ and then $X_i = Y_i \oplus G(X_j;\, a_r, Z_r)$, applying the rounds in reverse order. Because the pairs are disjoint within a round, all $\nb/2$ updates of a round are independent, and the partner distance doubles each round, so the pass completes in $R$ synchronization-bounded rounds with no ciphertext chain. The claim here is about topology, execution depth and invertibility. It is not a claim that every output byte functionally depends on every input byte: the pair map $Y_j = R\,X_i \oplus (I\oplus R^2)X_j \oplus (RZ_r\oplus Z_r)$ loses its dependence on $X_j$ whenever $R^2$ is the identity, which the one-byte rotation control admits when $a_r\equiv 0$. The block count $\nb$ is restricted to a power of two (default $\nb=512$, used throughout the evaluation). Version~2 restricts $\nb$ to powers of two, so every round pairs every block and no partner index falls outside the array; every configuration reported in this paper satisfies that restriction. The implementation retains a partner mask for robustness, but non-power-of-two $\nb$ is outside the specification. Section~\ref{sec:results} reports NPCR and UACI with and without the pass; because a one-pixel change also changes the digest $D$ and therefore regenerates every per-block schedule, those figures measure the content-keyed rescheduling rather than propagation attributable to the mixing pass alone.

\subsection{Encryption and decryption algorithms}\label{sec:algs}

\begin{figure*}[tp]
\centering
\includegraphics[width=\linewidth]{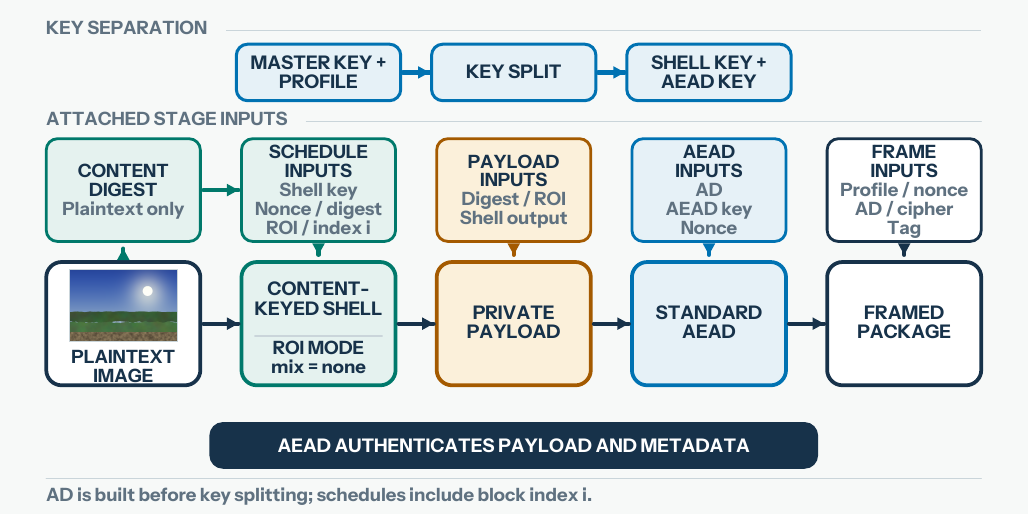}
\caption{Encryption data flow, with the destination-specific inputs to each stage listed above it. Key separation takes the master key and profile only, and the digest is taken over the plaintext alone (Section~\ref{sec:algs}, Algorithm~\ref{alg:enc})}
\label{fig:encryption_process}
\end{figure*}

Figure~\ref{fig:encryption_process} illustrates the forward encryption path, with each stage's inputs listed directly above it. Key separation comes first and takes the master key and the chosen profile only (Section~\ref{sec:kdf}), with the nonce playing no part in it. The digest is taken over the plaintext alone, $D=\mathrm{SHA\text{-}256}(P)$, so neither the nonce nor the region mask reaches it. Each block's schedule material is then an independent keyed call on $(\Kshell,N,D,i)$, giving $\mathit{KS}_i$, $\mathit{MK}_i$, $\mathit{PK}_i$ for flagged blocks, and the per-round controls $a$ and $Z$ of Table~\ref{tab:kmaccalls}; the block index $i$ is what makes the derivation indexed, and therefore parallel. The content-keyed DNA shell applies substitution and masking, padding, the ROI-gated permutation, and the optional butterfly over $R=\lceil\log_2\nb\rceil$ rounds, producing \(C_{\mathrm{shell}}\); in ROI mode the effective mix is forced to \texttt{none}, which is the value $\mathit{AD}$ then carries. Digest, region geometry, and shell output form the private payload $M = D \concat G_{\mathrm{ROI}}(m,\rho) \concat \Cshell$, which the standardized core encrypts and authenticates as $(\CAEAD,T)=\mathsf{AEAD.Enc}_{\KAEAD}(N,\mathit{AD},M)$, instantiated by either AES-256-GCM or Ascon-AEAD128. The associated data is authenticated but not encrypted, and is canonically encoded before the key split. The framed package $\pkgtuple$ therefore provides confidentiality, integrity, and metadata binding at once. The digest is never transmitted in the clear: it is encrypted and authenticated inside the payload, so the receiver recovers it only after successful verification and then uses it to regenerate the inverse shell schedule.

The mixing flag, image dimensions, channel count, and sequence information are encoded in $\mathit{AD}$, while the region-of-interest geometry travels inside the AEAD-encrypted payload (Section~\ref{sec:order}), so encryption and decryption use the same authenticated interpretation of the package. \emph{Canonical associated-data encoding.} The construction encodes $\mathit{AD}$ as the ASCII string
\[
\texttt{v2|H\,x\,W\,[x\,C]|\profile|nb=$\nb$|mix=$\langle$flag$\rangle$},
\]
with a leading, authenticated construction-version tag, the dimension fields written in decimal and separated by the ASCII letter \texttt{x} (the channel field is present only for multi-channel images), and, in deployment, a trailing monotone freshness field \texttt{|seq=$\langle n\rangle$} carried for a receiver policy that this work does not implement (Section~\ref{sec:threat}). This is the reference encoding: the published test vectors pin it byte for byte, so an implementer can check an encoder against Online Resource~1, Table~\suptab{testvectors} rather than against prose. Two examples from those vectors are \texttt{v2|8x8|AES-256-GCM|nb=4|mix=butterfly} for an $8\times8$ grayscale image and \texttt{v2|4x4x3|AES-256-GCM|nb=4|mix=butterfly} for a $4\times4$ RGB image. For the encoding to be canonical---one value, one byte string---the numeric fields are constrained: every integer is written in shortest-form decimal with no leading zeros (\texttt{0} itself is the single digit), no sign, and no whitespace; $H$, $W$ and $C$ are bounded by the overflow checks of Algorithm~\ref{alg:enc}; the separator between dimension fields is the single ASCII letter \texttt{x} (0x78), never the multiplication sign; and the mixing flag is drawn from the closed vocabulary \texttt{none}, \texttt{butterfly}---Algorithms~\ref{alg:enc} and~\ref{alg:dec} specify no serial branch, so \texttt{serial} is not a v2 wire value and a receiver rejects it; the serial arm survives only as the non-normative ablation P6. A receiver rejects any $\mathit{AD}$ that violates these rules rather than normalising it, since two encodings of one value would give two packages with the same meaning but different tags. Every field is either fixed or self-terminating at the \texttt{|} delimiter, which does not occur inside any field, so the encoding parses unambiguously; the receiver takes the version, $\nb$, and the mixing flag from $\mathit{AD}$ only, never from unauthenticated package fields.

We are explicit about the scope of this specification. What is normative here is the cryptographic construction: the derivation interface of Table~\ref{tab:kmaccalls}, the transform and its parameters, the payload $D\concat G_{\mathrm{ROI}}(m,\rho)\concat\Cshell$, and what the associated data authenticates. The byte layout above is the reference encoding used throughout this work and pinned by the published vectors, not a transport format: a deployment that needs explicit outer lengths, a binary header, or a container such as CBOR may substitute one, provided the authenticated fields and their values are preserved, since the tag is computed over $\mathit{AD}$ as encoded. We do not specify such a container here because none was implemented or tested, and an untested grammar in a specification is worse than an acknowledged boundary.

\emph{Canonical ROI geometry.} The geometry field has the fixed byte-level form
\[
G_{\mathrm{ROI}} = \underbrace{\texttt{0x01}}_{\text{version}} \concat \underbrace{m}_{\text{mode}} \concat \underbrace{\rho\text{-bitmap}}_{\lceil \nb/8\rceil\ \text{bytes}},
\]
where mode $m=0$ denotes full-frame operation and $m=1$ ROI-selective operation, and bit $i$ of the bitmap (most-significant-bit first within each byte) is the block flag $\rho_i$. When $\nb$ is not a multiple of eight the bitmap carries $8\lceil \nb/8\rceil-\nb$ trailing bits beyond the last block, and the two modes fill them differently: in full-frame mode every bit of the bitmap is set, trailing bits included, while in ROI mode the trailing bits are zero. A receiver must accept both patterns and must not infer a block count from them; $\nb$ comes from the authenticated associated data. The published vectors fix both cases: $\texttt{01 00 ff}$ for full-frame operation at $\nb=4$, where the four trailing bits are set, and $\texttt{01 01 18}$ for an ROI mask at $\nb=8$ selecting blocks three and four. The field is $2+\lceil \nb/8\rceil$ bytes, 66 bytes at the default $\nb=512$, \emph{independent of image size and mask complexity}: any mask geometry, rectangles, polygons, connected or not, is first rasterised to block granularity, so the wire format needs no shape vocabulary and the package length leaks nothing about the region. The receiver rejects, before any inverse step, a geometry field with a wrong version, mode, length, or an all-ones inconsistency in full-frame mode; in ROI mode the global mixing pass is disabled (its butterfly would couple non-ROI blocks) and the authenticated mixing flag must agree, or the package is rejected. Empty, full-frame, rectangular, and disconnected (real BraTS) geometries are exercised by the released tests, and the ROI test vector includes the exact $G_{\mathrm{ROI}}$ bytes. Algorithms~\ref{alg:enc} and~\ref{alg:dec} state the procedures. The \textbf{in parallel} loops mark the data-parallel blocks; only the global mixing pass and the AEAD call introduce synchronization.

\begin{algorithm*}[tp]
\fontsize{8.5}{10.5}\selectfont
\caption{Encryption}\label{alg:enc}
\begin{algorithmic}[1]
\Require plain image $P$ ($L$ bytes flattened in raster order), master key $K$, profile label $\profile$, profile-specific nonce $N$, block count $\nb$ (a power of two), $\mathit{mix} \in \{\texttt{none},\texttt{butterfly}\}$, optional ROI mask
\Ensure package $\pkgtuple$ \Comment{a tuple of named fields; the serialization is a deployment choice}
\State \textbf{reject} unless $L\ge 1$ and $\nb$ is a power of two with $1\le\nb\le 2^{32}$ \Comment{$\nb$ is validated before it is used as a divisor}
\State $B \gets \lceil L/\nb \rceil$;\quad $R \gets \log_2 \nb$
\State \textbf{reject} unless $B \le 2^{31}$, $\profile$ is a defined profile with its nonce length matching $|N|$, and the products $L=HWC$, $\nb B$ and $4B$ are computable without overflow \Comment{$B \le 2^{31}$ keeps the signed 64-bit composite sort key $\mathit{PK}_i[t]\cdot B + t$ overflow-free}
\State derive the block flags $\rho$ from the ROI mask (all ones in full-frame mode); \textbf{if} ROI mode \textbf{then} set $\mathit{mix} \gets \texttt{none}$
\State $\mathit{AD} \gets \texttt{v2|}\,$canonical encoding of (dimensions, channels, $\profile$, $\nb$, $\mathit{mix} \in \{\texttt{none},\texttt{butterfly}\}$, freshness fields)
\State $D \gets \mathrm{SHA\text{-}256}(P)$;\quad $\mathit{ctx} \gets N \concat D$
\State $\KAEAD \concat \Kshell \gets \mathrm{KMAC}(K,\ \profile,\ \text{\ttfamily ARCAE-v2-key-split},\ L_{\mathrm{AEAD}}{+}32)$
\For{each block $i=0,\ldots,\nb-1$ \textbf{in parallel}} \Comment{indexed schedule derivation, Eq.~\eqref{eq:streams}}
  \State $\mathit{KS}_i \gets \mathrm{KMAC}(\Kshell, \mathit{ctx}\concat i, \text{\ttfamily ARCAE-v2-ks}, B)$;\quad $\mathit{MK}_i \gets \mathrm{KMAC}(\Kshell, \mathit{ctx}\concat i, \text{\ttfamily ARCAE-v2-xmask}, B)$
  \If{$\rho_i = 1$} \State $\mathit{PK}_i \gets \mathrm{KMAC}(\Kshell, \mathit{ctx}\concat i, \text{\ttfamily ARCAE-v2-perm}, 4B)$ \EndIf
\EndFor
\State $a \gets \mathrm{KMAC}(\Kshell, \mathit{ctx}, \text{\ttfamily ARCAE-v2-arot}, R)$
\State $Z \gets \mathrm{KMAC}(\Kshell, \mathit{ctx}, \text{\ttfamily ARCAE-v2-zmask}, R B)$
\State $x[t] \gets \mathrm{Sub}[\mathit{KS}_{\lfloor t/B\rfloor}[t \bmod B],\,P[t]] \oplus \mathit{MK}_{\lfloor t/B\rfloor}[t \bmod B]$ for all $t < L$ \textbf{in parallel} \Comment{keyed substitution + mask}
\State zero-pad $x$ from $L$ to $\nb B$ bytes; view $x$ as blocks $X_0,\dots,X_{\nb-1}$ of $B$ bytes
\For{each block $i$ with $\rho_i = 1$ \textbf{in parallel}}
  \State $\pi_i \gets \mathrm{argsort}_t\big(\mathit{PK}_i[t]\cdot B + t\big)$;\quad $X_i \gets X_i[\pi_i]$ \Comment{stable argsort permutation}
\EndFor
\If{$\mathit{mix} = \texttt{butterfly}$ in $\mathit{AD}$}
  \For{$r = 0,\ldots,R-1$} \Comment{butterfly mixing, Eqs.~\eqref{eq:mix1}--\eqref{eq:mix2}}
    \State \textbf{in parallel} for each pair $\{i,\, j=i\oplus 2^r\}$ with bit $r$ of $i$ clear:
    \State \quad $X_i \gets X_i \oplus G(X_j; a_r, Z_r)$ \Comment{pairs are independent; the two lines within a pair are not}
    \State \quad $X_j \gets X_j \oplus G(X_i; a_r, Z_r)$ \Comment{uses the \emph{updated} $X_i$}
  \EndFor
\EndIf
\State $\Cshell \gets X_0 \concat \cdots \concat X_{\nb-1}$ \Comment{$\nb B$ bytes, padding included}
\State $(\CAEAD, T) \gets \mathrm{AEAD.Enc}_{\KAEAD}(N, \mathit{AD}, D \concat G_{\mathrm{ROI}}(m,\rho) \concat \Cshell)$
\State \Return $\pkgtuple$
\end{algorithmic}
\end{algorithm*}

\begin{algorithm*}[tp]
\fontsize{8.5}{10.5}\selectfont
\caption{Decryption}\label{alg:dec}
\begin{algorithmic}[1]
\Require package $\langle \profile', N, \mathit{AD}, \CAEAD, T \rangle$, master key $K$, configured profile $\profile$
\Ensure plain image $P$, or the single public error value $\bot$
\State \textbf{reject and halt unless} $\profile' = \profile$, $\profile$ is a defined profile, and $|N|$ equals that profile's nonce length \Comment{outer header, not yet authenticated: an early reject only, and the received label never selects the core}
\State $\KAEAD \concat \Kshell \gets \mathrm{KMAC}(K,\ \profile,\ \text{\ttfamily ARCAE-v2-key-split},\ L_{\mathrm{AEAD}}{+}32)$
\State $(\textit{ok}, M) \gets \mathrm{AEAD.Dec}_{\KAEAD}(N, \mathit{AD}, \CAEAD, T)$
\If{\textit{ok} is false}
  \State \textbf{reject and halt} \Comment{no inverse shell operation on unverified data}
\EndIf
\State \textbf{reject} unless the authenticated $\mathit{AD}.\profile$ equals the configured $\profile$ \Comment{the tag proves $\mathit{AD}$ was not altered, not that its profile is the one this receiver used}
\State recover the version tag, $L$, $\nb$, and $\mathit{mix}$ from the authenticated $\mathit{AD}$; \textbf{reject} on an unknown version, on $L<1$, or on $\nb$ that is not a power of two in $[1,2^{32}]$, or on any $\mathit{mix}$ outside $\{\texttt{none},\texttt{butterfly}\}$ \Comment{$\nb$ is validated before $B$ is formed from it}
\State $B \gets \lceil L/\nb \rceil$; \textbf{reject} on $B > 2^{31}$, on a profile whose nonce length does not match $|N|$, or on any dimension product that overflows \Comment{every rejection in this algorithm returns the same single public error value}
\State $R \gets \log_2 \nb$
\State parse $M$ as $D$ (32 bytes), $G_{\mathrm{ROI}}$ ($2+\lceil\nb/8\rceil$ bytes), and $\Cshell$
\State decode $G_{\mathrm{ROI}} \to (\text{mode}, \rho)$; \textbf{reject} on malformed version, mode, length, or full-frame inconsistency; \textbf{reject} if mode is ROI and $\mathit{mix} \neq \texttt{none}$
\If{$|\Cshell| \neq \nb B$}
  \State \textbf{reject and halt} \Comment{authenticated-length check}
\EndIf
\State derive $\mathit{KS}_i$, $\mathit{MK}_i$ for all $i$, $\mathit{PK}_i$ for blocks with $\rho_i=1$, and $(a,Z)$, exactly as in Algorithm~\ref{alg:enc} \textbf{in parallel}
\State view $\Cshell$ as blocks $X_0,\dots,X_{\nb-1}$ of $B$ bytes
\If{$\mathit{mix} = \texttt{butterfly}$ in $\mathit{AD}$}
  \For{$r = R-1,\ldots,0$} \Comment{inverse butterfly, rounds reversed}
    \State \textbf{in parallel} for each pair $\{i,\, j=i\oplus 2^r\}$ with bit $r$ of $i$ clear:
    \State \quad $X_j \gets X_j \oplus G(X_i; a_r, Z_r)$ \Comment{reverse of the forward order}
    \State \quad $X_i \gets X_i \oplus G(X_j; a_r, Z_r)$ \Comment{uses the \emph{updated} $X_j$}
  \EndFor
\EndIf
\For{each block $i$ with $\rho_i = 1$ \textbf{in parallel}}
  \State $\pi_i \gets \mathrm{argsort}_t\big(\mathit{PK}_i[t]\cdot B + t\big)$;\quad $X_i \gets X_i[\pi_i^{-1}]$
\EndFor
\State $x \gets X_0 \concat \cdots \concat X_{\nb-1}$ truncated to the first $L$ bytes \Comment{discard padding}
\State $P[t] \gets \mathrm{Sub}^{-1}[\mathit{KS}_{\lfloor t/B\rfloor}[t \bmod B],\,x[t] \oplus \mathit{MK}_{\lfloor t/B\rfloor}[t \bmod B]]$ for all $t < L$ \textbf{in parallel}
\If{$\mathrm{SHA\text{-}256}(P) \neq D$}
  \State \textbf{reject and halt} \Comment{consistency check after authentication}
\EndIf
\State \Return $P$ reshaped to the authenticated dimensions
\end{algorithmic}
\end{algorithm*}

\begin{figure*}[tp]
\centering
\includegraphics[width=\linewidth]{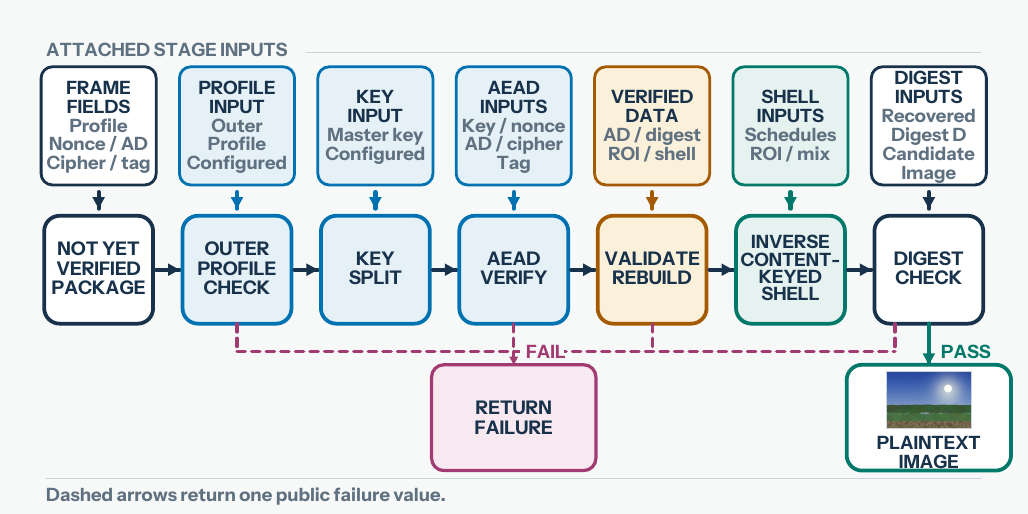}
\caption{Decryption data flow in execution order: outer-profile validation, key split, tag verification, schedule reconstruction, inverse shell and digest check, with one public failure value on the dashed rail (Algorithm~\ref{alg:dec})}
\label{fig:decryption_process}
\end{figure*}

Figure~\ref{fig:decryption_process} shows the authenticated decryption workflow, laid out in the order the receiver executes it. The arriving package is not yet verified, and the figure is arranged so that nothing derived from it is trusted before the stage that establishes it. An outer profile check comes first: it compares the received profile identifier against the receiver's configured profile and checks the nonce length, reading unauthenticated header bytes and able only to reject, so the received label never selects the core. Only then is the key split performed, keyed on the \emph{configured} profile. The receiver then verifies the AEAD tag using the nonce and associated data; invalid packages are rejected immediately, so adversarial or malformed ciphertexts are never processed by the inverse shell. Verification releases the authenticated $\mathit{AD}$ and payload $M$, and validation proceeds on authenticated values only: that $\mathit{AD}.\profile$ equals the configured profile, together with the version, the dimensions and their overflow bounds, a power-of-two $\nb$ with $B\le 2^{31}$, the mixing flag, the payload and $\Cshell$ lengths, the ROI version, mode and tail bits, and that ROI mode implies mix $=$ \texttt{none}. The receiver regenerates the same per-block schedules from $(\Kshell,N,D,i)$, reverses the global mixing (when enabled), the ROI permutation, the padding, the mask and the substitution, and finally checks that the recovered image digest matches \(D\) before reshaping to the authenticated dimensions. Four stages can fail, and each returns the same single public error value $\bot$; no timing equivalence is claimed.

\subsection{Grayscale and RGB handling}\label{sec:rgb}

RGB images are processed as packed three-channel byte streams, flattened in raster order so that all channels share one stream (Section~\ref{sec:shell_spec}). Single-channel medical slices (for example brain MRI from BraTS) are processed in their native grayscale form by the same mechanism, so one construction covers both without replicating grayscale to RGB. ROI-selective operation is defined per block: the ROI geometry induces a block flag vector $\rho$, where $\rho_i=1$ iff block $i$ overlaps the region of interest; the keyed byte substitution is applied everywhere, while the per-block permutation $\pi_i$ is applied only to blocks with $\rho_i=1$ (non-ROI blocks keep the identity permutation), which concentrates the dominant shell cost inside the region. ROI selectivity changes only the shell-schedule intensity; the AEAD tag always authenticates the complete package, including ROI and non-ROI regions. The ROI geometry is carried inside the AEAD-encrypted payload (Section~\ref{sec:order}), so the receiver recovers the same region map, and hence the same $\rho$, only after verification. When ROI geometry is generated automatically rather than supplied, any upstream segmentation or feature-analysis stage, such as colour-feature extraction by image thinning \cite{AbuFaraj2022ImageThinning}, can inform the region map; in this paper the geometry is provided as a fixed-length field in the encrypted payload, which keeps the construction simple and verifiable.

\subsection{Complexity}\label{sec:complexity}

We analyse cost per image, writing $L$ for the image size in bytes and $n_b$ for the number of shell blocks, which grows linearly with $L$ at a fixed block size. Four quantities govern an edge deployment: total work, critical-path depth (the parallel time reachable with enough lanes), auxiliary space, and how work and depth combine into speedup on a bounded number of processors. Table~\ref{tab:complexity} collects the per-stage figures, and the paragraphs below explain them. (The block-size study of Section~\ref{sec:results}, and the default configuration, instead hold $n_b=512$ fixed and grow the block size $B$ with the image; there $R=\lceil\log_2 n_b\rceil$ is constant, so the mixing factor collapses to a constant while the argsort factor $\log B$ grows slowly with $L$. The two regimes are consistent: work is quasi-linear in $L$ either way, and the depth is $\Theta(\log n_b)$ in $n_b$ only when $n_b$ scales with the image.)

\emph{Model.} We state costs in a CREW PRAM abstraction and report spans at two processor granularities, one processor per byte ($P = \nb B$) and one per block ($P=\nb$), because ``constant depth given $\nb$ lanes'' would otherwise hide the $\Theta(B)$ work a lane performs inside its block.

\emph{Work and span.} Table~\ref{tab:complexity} gives the per-stage figures; Online Resource~1 discusses them stage by stage

\emph{Space.} The working set is $\Theta(L)$ throughout; Online Resource~1 states the constants.

\emph{From asymptotics to measured throughput.} With $p$ processors, Brent's theorem bounds parallel time by $\Theta\!\left(L(\log n_b+\log B)/p + B/r_K + \log n_b + \log B\right)$, so for any realistic edge width the computation is work-bound. The bound establishes that sufficient parallel work exists to permit scaling with $p$; realized speedup remains limited by scheduling overhead, implementation constants and memory behaviour, and Section~\ref{sec:results} measures $4.44\times$ on eight cores at $2048^2$. Host-side schedule derivation accounts for about 86.5\% of the summed timed regions in the five-component composite estimate (Section~\ref{sec:gpu_results}); the indexed derivation removes the structural obstacle, since blocks' schedules can now be produced concurrently on the device, and the corresponding kernel and its re-measurement are the scripted next step.

Algorithms~\ref{alg:enc} and~\ref{alg:dec} give the encryption and decryption procedures, and Figures~\ref{fig:encryption_process} and~\ref{fig:decryption_process} show the encryption and decryption paths. To make the specification independently checkable at the byte level, Online Resource~1, Table~\suptab{testvectors} provides deterministic test vectors covering grayscale, RGB, a non-divisible length exercising the padding rule, both KMAC256 backends, both AEAD profiles, and the ROI path, with every intermediate value released alongside the harness.

\begin{table*}[tp]
\centering
\footnotesize
\caption{Asymptotic cost of each stage for an image of $L$ bytes split into $n_b$ blocks of $B=\lceil L/n_b\rceil$ bytes. \emph{Work} is total operations; \emph{span} is the critical-path length in a CREW PRAM with one processor per byte (Section~\ref{sec:complexity} also states block-granularity spans); \emph{aux.\ space} is memory beyond the image buffers. Schedule derivation is indexed per block (three keyed KMAC256 calls per block, rate $r_K$), so its span parallelizes across blocks; counter-form scheduling removes the ciphertext chain, so the transform's span is logarithmic rather than linear in $n_b$.}
\label{tab:complexity}
\begin{tabular}{@{}lccc@{}}
\toprule
Stage & Work & Span (byte granularity) & Aux.\ space \\
\midrule
Digest $D=H(P)$ & $\Theta(L)$ & $\Theta(L/b)^{\dagger}$ & $\Theta(1)$ \\
Subkey derivation & $\Theta(1)$ & $\Theta(1)$ & $\Theta(1)$ \\
Schedule derivation (indexed, Eq.~\eqref{eq:streams}) & $\Theta(L)$ & $\Theta(B/r_K)$ & $\Theta(L)^{\S}$ \\
Keyed substitution $+$ mask & $\Theta(L)$ & $\Theta(1)$ & $\Theta(1)$ \\
Permutation generation (argsort) & $\Theta(L\log B)$ & $\Theta(\log B)$ & $\Theta(L)$ \\
Permutation application (gather) & $\Theta(L)$ & $\Theta(1)$ & $\Theta(1)$ \\
Butterfly mixing & $\Theta(L\log n_b)$ & $\Theta(\log n_b)$ & $\Theta(1)$ \\
AEAD core (enc/dec) & $\Theta(L)$ & $\Theta(1)$--$\Theta(L/b)^{\ddagger}$ & $\Theta(1)$ \\
\midrule
\textbf{Shell + schedules}$^{\P}$ & $\Theta(L(\log n_b{+}\log B))$ & $\Theta(B/r_K{+}\log n_b{+}\log B)$ & $\Theta(L)$ \\
Serial content-aware baseline & $\Theta(L)$ & $\Theta(L)$ & $\Theta(L)$ \\
\bottomrule
\end{tabular}\\[3pt]
{\footnotesize $\dagger$~Merkle--Damg\aa rd hashing is sequential over its $b$-byte input blocks; a tree hash lowers this to $\Theta(\log(L/b))$ if the digest becomes a bottleneck. $\P$~the total for the stages this construction adds, taking the digest and the AEAD as given primitives: their own $\Theta(L/b)$ chains appear in their rows and are not absorbed here. $\ddagger$~CTR encryption has span $\Theta(1)$; the GHASH or sponge authenticator is a $\Theta(L/b)$ chain unless split by Horner evaluation. $\S$~The schedule material totals $6\nb B+R(B{+}1)$ bytes (Section~\ref{sec:kdf}); the indexed derivation permits on-demand per-block generation instead of materialization.}
\end{table*}

\section{Security Model and Analysis}\label{sec:security}

\subsection{Syntax and security goals}

We formalize the construction as an \emph{authenticated reproducible content-aware encryption} (ARCAE) scheme and state the goals it is designed to meet. The scheme is built from a nonce-based AEAD scheme $\Pi=(\mathsf{AEAD.Enc},\mathsf{AEAD.Dec})$, a collision-resistant hash $H$, a standardized keyed derivation function $F$ (KMAC256, Section~\ref{sec:kdf}) used for key and schedule derivation, and a keyed, deterministic shell family $\Shell$ (Section~\ref{sec:shell_spec}), which is additionally injective with an efficient inverse where exact recovery is claimed.

\begin{definition}[ARCAE construction]\label{def:arcae}
Let $\theta=(\profile,\nb,\mathit{mix})$ be the versioned public configuration and $\freshness$ the freshness fields of Section~\ref{sec:nonce}. Let $m\in\{0,1\}$ be the mode bit (full-frame or ROI-selective) and $\rho\in\{0,1\}^{\nb}$ the private region vector, with canonical encoding $G_{\mathrm{ROI}}(m,\rho)$ (Section~\ref{sec:algs}). The pair $(m,\rho)$ is \emph{admissible for $\theta$} if $m=0$ implies $\rho=1^{\nb}$ and $m=1$ implies $\mathit{mix}=\texttt{none}$. Write $\mathsf{pkg}=\pkgtuple$ for the framed package. The scheme is the triple $(\mathrm{KeyGen},\mathrm{Enc},\mathrm{Dec})$ with
\[
\begin{aligned}
\mathrm{Enc}(K,N,P,m,\rho,\freshness;\theta) &\to \mathsf{pkg},\\
\mathrm{Dec}(K,\mathsf{pkg};\profile^{*}) &\to P \ \text{or}\ \bot .
\end{aligned}
\]
$\mathrm{KeyGen}$ returns a 32-byte master key $K$ drawn uniformly from an approved random bit generator and used for no other purpose (Section~\ref{sec:keygen}); the $2^{256}$ key-space figure is conditional on that rule, because a 256-bit container does not by itself carry 256 bits of entropy. Associated data is \emph{not} an input: encryption constructs it, and decryption recovers every configuration field from it after verification. The package is a tuple of named fields and its serialization is a deployment choice.

\emph{Encryption.} On master key $K$, nonce $N$, an $L$-byte image $P$ with dimensions $(H,W,C)$, mode bit $m$, region vector $\rho$, freshness fields $\freshness$, and configuration $\theta$, encryption rejects unless $L\ge1$, $\nb$ is a power of two in $[1,2^{32}]$, $B=\lceil L/\nb\rceil\le 2^{31}$, $\profile$ is defined with nonce length $|N|$, the dimension products are computable without overflow, and $(m,\rho)$ is admissible for $\theta$. It then forms the canonical associated data
\[
\mathit{AD}=\mathrm{enc}_{\mathit{AD}}\bigl((H,W,C),\ \theta,\ \freshness\bigr)
\]
of Section~\ref{sec:algs}, in which $\freshness$ is empty in every configuration evaluated here---the monotone freshness field is specified for deployment and is neither implemented nor measured in this work (Section~\ref{sec:threat})---computes the digest $D=H(P)$, derives $(\KAEAD,\Kshell)$ by the single key-split call of Equation~\eqref{eq:kdf} with $K$ supplied as the KMAC key and never as part of the message, applies the shell
\[
\Cshell=\Shell_{\Kshell,N,D,\theta,m,\rho}(P)\in\{0,1\}^{8\nb B},
\]
and outputs $(\CAEAD,T)=\mathsf{AEAD.Enc}_{\KAEAD}\bigl(N,\mathit{AD},\,D\concat G_{\mathrm{ROI}}(m,\rho)\concat\Cshell\bigr)$ together with $\profile$, $N$ and $\mathit{AD}$. The transform carries $(\theta,m,\rho)$ because all three change the mapping: $\nb$ and $B$ fix the block geometry, $\mathit{mix}$ selects the coupling pass, $m$ selects the mode, and $\rho$ gates which blocks receive a permutation. We write $\Shell$ for the shell family and reserve $T$ for the authentication tag.

\emph{Decryption.} On master key $K$, a received package $\langle\profile',N,\mathit{AD},\CAEAD,T\rangle$, and the receiver's \emph{configured} profile $\profile^{*}$---the only configuration supplied externally---decryption proceeds in this order.
\begin{enumerate}\itemsep2pt
\item Reject unless $\profile'=\profile^{*}$, $\profile^{*}$ is defined, and $|N|$ is its nonce length. This reads unauthenticated header bytes, can only reject, and never lets the received label select the core.
\item Derive $(\KAEAD,\Kshell)$ from $\profile^{*}$ by Equation~\eqref{eq:kdf}.
\item $M\gets\mathsf{AEAD.Dec}_{\KAEAD}(N,\mathit{AD},\CAEAD,T)$; if $M=\bot$, return $\bot$. No inverse operation runs on unverified data.
\item Recover $\theta=(\profile_{\mathit{AD}},\nb,\mathit{mix})$, the dimensions and $\freshness$ from the now-authenticated $\mathit{AD}$. Reject on an unknown version, on $\profile_{\mathit{AD}}\neq\profile^{*}$---a comparison the tag does not supply, since it proves only that $\mathit{AD}$ is unaltered---on $L<1$, on $\nb$ that is not a power of two in $[1,2^{32}]$, on $B=\lceil L/\nb\rceil>2^{31}$, or on any dimension product that overflows.
\item Parse $M$ as $D$ (32 bytes), the fixed-length $G_{\mathrm{ROI}}$ ($2+\lceil\nb/8\rceil$ bytes) and $\Cshell$; decode $(m,\rho)$ from $G_{\mathrm{ROI}}$ and reject an inadmissible pair or $|\Cshell|\neq\nb B$.
\item Compute $P=\Shell^{-1}_{\Kshell,N,D,\theta,m,\rho}(\Cshell)$ (inverse mixing, inverse permutation, truncation of the padding to $L$ bytes, inverse substitution) and return $P$ reshaped to the authenticated dimensions iff $H(P)=D$.
\end{enumerate}
Every rejection returns the same public error value $\bot$, so the returned value reveals nothing about which check failed. This is a claim about the returned value only: the reference implementation is not constant-time, and no claim is made that the failures are indistinguishable through timing or any other side channel.
\end{definition}

\begin{definition}[AE security]\label{def:ae}
Let $\Pi$ be a nonce-based AEAD scheme. In the \emph{confidentiality game}, a nonce-respecting adversary $\mathcal{A}$ (one that never repeats a nonce across encryption queries under the same key) adaptively queries an encryption oracle on tuples $(N,\mathit{AD},M)$ and must distinguish the real oracle $\mathsf{Enc}_K$ from an ideal oracle $\$$ that returns an independent uniformly random string of the same length; its advantage is
$\mathsf{Adv}^{\mathsf{ind\$\text{-}cpa}}_{\Pi}(\mathcal{A}) = \big|\Pr[\mathcal{A}^{\mathsf{Enc}_K}{=}1]-\Pr[\mathcal{A}^{\$}{=}1]\big|$.
In the \emph{integrity game}, $\mathcal{A}$ additionally holds a verification oracle and wins if it submits a package that verifies although it was never output by the encryption oracle. For $\Pi$ the package is $(N,\mathit{AD},C,T)$; for ARCAE it is the complete framed package $\langle\profile',N,\mathit{AD},\CAEAD,T\rangle$ submitted against a fixed configured profile $\profile^{*}$, so the outer identifier is part of what the adversary may modify. Modifying it either fails the preliminary equality check of Definition~\ref{def:arcae}, which returns $\bot$ without deriving a key, or leaves $\profile'=\profile^{*}$, in which case the query is an ordinary forgery against the underlying AEAD under the key that identifier selects. The outer field therefore adds no forgery avenue and needs no separate term. $\mathsf{Adv}^{\mathsf{int\text{-}ctxt}}_{\Pi}(\mathcal{A})$ is the probability of such a forgery. $\Pi$ is a secure AEAD if both advantages are negligible for every efficient nonce-respecting $\mathcal{A}$. The same games define AE security of the composed ARCAE scheme, with the image $P$ in the role of the message. An encryption query is $(N,\theta,m,\rho,\freshness,P)$, matching the interface of Definition~\ref{def:arcae}: the adversary does \emph{not} supply $\mathit{AD}$, which the game constructs canonically from $\theta$, the dimensions of $P$ and $\freshness$ exactly as $\mathrm{Enc}$ does. Queries are restricted to those $\mathrm{Enc}$ accepts, that is, to a defined $\profile$ with $|N|$ its nonce length, a power-of-two $\nb$ with $B\le 2^{31}$, dimensions consistent with $|P|$, and $(m,\rho)$ admissible for $\theta$. Restricting the oracle this way is what makes the game the same object as the algorithm: an adversary allowed to submit metadata inconsistent with its own plaintext would be attacking a scheme the specification does not define. Within that restriction the adversary chooses $\theta$, $m$ and $\rho$ freely, so the ROI mode confers no additional secrecy in the game and is not required to. For ARCAE the ideal oracle returns $\langle \profile, N, \mathit{AD}, U\rangle$, where $U$ is an independent uniform string of length $|\CAEAD|+|T|$: the public profile, nonce and associated data are unchanged, since they are adversary-visible by construction and nothing is claimed about them. This real-or-random formulation ($\mathsf{IND\$}$) is the standard notion for nonce-based encryption~\cite{rogaway2004nonce} and implies the left-or-right formulation; $\mathsf{IND\$}$-CPA together with $\mathsf{INT\text{-}CTXT}$ implies security under chosen-ciphertext attack by the standard composition~\cite{bellare2000relations}.
\end{definition}

\begin{definition}[Exact reproducibility]\label{def:rep}
Assume, in addition to the conditions of Theorem~\ref{thm:inherit}, that $\Shell_{\Kshell,N,D,\theta,m,\rho}$ is injective on $L$-byte images and that $\Shell^{-1}$ is efficiently computable from the derived schedules. The scheme is then reproducible if, for every $(K,N,\theta,m,\rho,\freshness,P)$ with $(m,\rho)$ admissible for $\theta$ and honest encryption $C$, decryption under the configured $\profile^{*}=\profile$ returns $P$ and the receiver reconstructs the exact global schedule $S$ of Equation~\eqref{eq:slice}, derived from the recovered digest, that the sender used. Reproducibility is required of the material the sender actually derived: in region mode no $\mathit{PK}_i$ exists for blocks with $\rho_i=0$, and none is reproduced.
\end{definition}

\begin{definition}[No digest-level plaintext-relation leakage]\label{def:noleak}
The scheme leaks no digest-level plaintext relation if the plaintext digest and all digest-derived shell schedules are absent from the public transcript. For equal-length images encrypted under fresh nonces, the transmitted packages are computationally indistinguishable except for public metadata carried in associated data, such as dimensions, channel count, and sequence information. Region-of-interest geometry is likewise fixed-length inside the payload (Section~\ref{sec:order}). Thus the transcript does not expose plaintext equality through a raw or deterministic plaintext-digest field.
\end{definition}

\subsection{Security analysis}

\begin{theorem}[AE inheritance; the shell does not weaken AE]\label{thm:inherit}
Fix one profile $\profile$, so that a single $\KAEAD$ is in play. The theorem is stated for that fixed profile only. We make no multi-profile claim: a deployment running two profiles under one master key would need a multi-key argument over the distinct derived keys, which we neither state nor prove here, and nothing elsewhere in the paper relies on one. This has an operational consequence and we state it as a requirement rather than leave it implicit: \emph{the proved instantiation uses one profile per master key}. A deployment that needs both the AES-256-GCM and the Ascon-AEAD128 profile must provision independent master keys, unless and until a multi-key proof is supplied. The construction makes running both under one key easy, so the restriction has to be written down. Suppose (a)~$\Pi$ is a secure nonce-based AEAD; (b)~for every $(\Kshell,N,D)$, every public configuration $\theta$ and every $(m,\rho)$ admissible for $\theta$, the map $\Shell_{\Kshell,N,D,\theta,m,\rho}$ of Definition~\ref{def:arcae} is deterministic and efficiently computable, and its output length $\nb B$ is a fixed public function of $\theta$ and the dimensions carried in $\mathit{AD}$. Injectivity and an efficiently computable $\Shell^{-1}$ are \emph{not} needed here and are not assumed: they are what exact recovery requires, and they are assumed separately in Definition~\ref{def:rep}. AE inheritance needs only that the payload be a well-defined string of publicly predictable length; and (c)~the single key-split call of Equation~\eqref{eq:kdf}, $\mathrm{KMAC}(K,\profile,\text{\ttfamily ARCAE-v2-key-split},L_{\mathrm{AEAD}}{+}32)$ with the secret $K$ in the key argument, is pseudorandom: no efficient distinguisher separates its output from a uniform string of the same length with advantage above $\epsilon_F$. With one profile fixed this is one call on one input, so no query factor arises, and nothing needs to be assumed about the schedule streams: the reduction computes them honestly from the shell key it samples. Their pseudorandomness matters for the image-domain properties of Section~\ref{sec:results}, not for AE inheritance. Then the ARCAE construction of Definition~\ref{def:arcae} \emph{inherits} the AE security of $\Pi$: for every nonce-respecting adversary $\mathcal{A}$ there exist $\mathcal{B}_1,\mathcal{B}_2$ of essentially the same running time with
\[
\begin{aligned}
\mathsf{Adv}^{\mathsf{ind\$\text{-}cpa}}_{\mathrm{ARCAE}}(\mathcal{A}) &\le \mathsf{Adv}^{\mathsf{ind\$\text{-}cpa}}_{\Pi}(\mathcal{B}_1)+\epsilon_F,\\
\mathsf{Adv}^{\mathsf{int\text{-}ctxt}}_{\mathrm{ARCAE}}(\mathcal{A}) &\le \mathsf{Adv}^{\mathsf{int\text{-}ctxt}}_{\Pi}(\mathcal{B}_2)+\epsilon_F.
\end{aligned}
\]
Under (a), (b) and (c) the construction inherits $\mathsf{IND\$}$-CPA and $\mathsf{INT\text{-}CTXT}$; it does \emph{not} establish correctness, which needs the injectivity and efficient inverse assumed in Definition~\ref{def:rep}. We call the pair a correct secure AE scheme only when both hold. Supplementary Note~S1 discusses assumption~(c) and the remaining standard conditions.
\end{theorem}
\noindent\emph{Proof.} A single key-split hybrid, then a reduction to the AEAD challenger for confidentiality and to its verification oracle for integrity. Given in full as Online Resource~1, Proof~S1.

\begin{theorem}[Parallel diffusion depth]\label{thm:depth}
Let $\nb$ be a power of two, let the shell use $\nb$ blocks of $B$ bytes, and let the butterfly mixing use partner rule $j=i\oplus 2^{r}$ over rounds $r=0,\dots,R-1$ with $R=\log_2 \nb$. In a CREW PRAM with one processor per byte, given the schedule material of Equation~\eqref{eq:streams}: (i)~the keyed substitution-plus-mask stage and each permutation application have span $O(1)$ and total work $O(L)$; generating all block permutations from the fixed-width composite keys has span $O(\log B)$, with work $O(L\log B)$ for the comparison argsort as implemented (or $O(L)$ with a radix realization); (ii)~the butterfly pass is invertible and completes in $R=\log_2 \nb$ synchronization rounds, each round updating $\nb/2$ disjoint pairs in parallel; and (iii)~the transform has no ciphertext-chain dependency, so its span is $\Theta(\log \nb + \log B)$, against $\Theta(L)$ for sequentially chained content-aware diffusion. Schedule derivation is indexed per block and accounted separately (Section~\ref{sec:complexity}): $\Theta(L)$ total work at span $\Theta(B/r_K)$, parallel across blocks.
\end{theorem}
\noindent\emph{Proof.} Each $S_i$ comes from independent keyed calls on $(\Kshell,N,D,i)$, and the butterfly pairs are disjoint within a round. Given in full as Online Resource~1, Proof~S2.

\begin{proposition}[Transcript-visible plaintext digests leak equality; AEAD-protected recovery does not]\label{prop:repnoleak}
(i)~If a scheme's framed package contains a field $\sigma=g(P)$ that is a deterministic function of the plaintext alone (for example, a raw plaintext digest transmitted as a public schedule seed), then two transmissions of equal plaintexts are linkable by comparing $\sigma$, under any nonce discipline. (ii)~ARCAE satisfies Definitions~\ref{def:rep} and~\ref{def:noleak} simultaneously: the receiver reconstructs the sender's schedule exactly, yet the transcript contains no such field, because $D$ is confined to the AEAD-encrypted payload and every schedule stream additionally depends on the fresh nonce $N$. (iii)~Payload confinement is not the only reconciliation: a seed transmitted as $\sigma=\mathrm{PRF}_{K'}(N\concat H(P))$ under an independent secret key $K'$ is pseudorandom and unlinkable across fresh nonces. To be clear about the direction: a PRF is not invertible, so a receiver cannot obtain $H(P)$ from $\sigma$. The transmitted $\sigma$ can be used directly as a schedule seed, or recomputed by a receiver that already holds $K'$ and $H(P)$; it cannot serve a receiver that needs to learn the digest.
\end{proposition}
\noindent\emph{Proof.} Determinism of $\sigma$ in $P$ forces equal digests on equal plaintexts; confinement inside the AEAD payload removes the transcript field. Given in full as Online Resource~1, Proof~S3.

Between the two reconciliations, ARCAE takes payload confinement. It adds no field to the package, reuses the AEAD protection already present, and needs no second secret key; the PRF-seed construction of part~(iii) is recorded because it is what a scheme that must transmit a public seed should use, not because ARCAE needs it.

Tamper resistance follows from AEAD verification. A modification to the AEAD ciphertext, authentication tag, nonce, or authenticated metadata causes verification failure except with the forgery probability of the selected AEAD, and the receiver rejects the package before running the inverse shell. This ordering prevents malformed or adversarial ciphertexts from being processed by the image-domain inverse transformation. After successful AEAD verification, the receiver derives the same shell schedule from $(\Kshell, N, D, i)$, applies the inverse shell, and recomputes $\mathrm{SHA\text{-}256}(P)$ as a final consistency check that must succeed for the plaintext to be released. Since the shell output is included inside the AEAD plaintext, every modification to the transmitted representation is checked by the AEAD tag before inverse shell processing, and passes only with that tag's forgery probability; the shell is therefore not exposed as an unauthenticated decryption surface.

The counter-form shell contributes resistance to image-domain differential patterns by deriving each block schedule independently from the secret key, nonce, digest, and block index. Since the schedule depends on the image digest, a one-pixel change alters the shell schedules globally. The global mixing pass couples blocks through fixed parallel rounds without introducing a sequential ciphertext chain. It is invertible and logarithmic in depth; we make no propagation claim for it, and the ablation of Section~\ref{sec:results} shows it does not change the image-domain statistics. The resulting avalanche behaviour is evaluated empirically through NPCR and UACI.

\section{Experimental Setup}\label{sec:setup}

The evaluation is organized to answer four questions: whether the scheme decrypts correctly, whether the AEAD layer rejects tampering before any inverse shell operation, whether the shell output exhibits the expected image-encryption statistics, and whether the counter-form design improves throughput and parallel scalability over our prior sequential design.

\subsection{Datasets and preprocessing}\label{sec:datasets}

\emph{Reproduced imagery.} All displayed images are author-generated by the released \texttt{make\_demo\_images.py}; the public datasets are used for quantitative evaluation only, and each experiment uses the dataset or synthetic-input scope stated in its methods and caption.

We evaluate on four public datasets spanning natural, standard-benchmark, remote-sensing, and medical content (Online Resource~1, Table~\suptab{datasets}). Two of them, Kodak and the USC-SIPI standard images, also enable direct per-image comparison with the image-encryption literature.

The Kodak Lossless True Color Image Suite \cite{kodak} is the standard natural-image benchmark for compression and encryption: 24 uncompressed RGB images at $768\times512$, rich in edges, smooth gradients, and textured regions. It gives continuity with the image-encryption literature and with earlier content-aware designs.

The USC-SIPI image database \cite{uscsipi} provides classic test images widely used in image-processing and image-encryption studies. The official Miscellaneous volume contains 44 images, including color and monochrome images at $256\times256$, $512\times512$, and $1024\times1024$ resolutions. In this work, CPU/GPU $\Cshell$ equality is verified on every USC-SIPI image in our local copy, authenticated round trips and tamper rejection on the twelve USC-SIPI members of the 48-image subset (Table~\ref{tab:correctness}), and image-statistical results are reported on a 39-image Miscellaneous subset after excluding images that are no longer available in our local distribution or are discouraged by current publication policies (notably the Lena/Lenna image, retired under current policy). The exact evaluated subset is listed in Online Resource~1, Table~\suptab{crossdata} and Online Resource~1, Table~\suptab{usc}, enabling direct comparison with commonly used test images such as Baboon, Peppers, Airplane, Sailboat, and Boat.

For remote sensing we use the UC~Merced land-use dataset \cite{yang2010ucmerced}, which contains 21 land-use classes with 100 images per class (for example agricultural, freeway, harbor, and dense residential) manually extracted from the USGS National Map; the images are commonly used at $256\times256$ resolution, with a small number at slightly different sizes in some packaged versions. Its high-frequency texture and structured scenes stress the diffusion stage differently from natural photographs.

For medical imaging we use brain-MRI slices from the BraTS brain-tumour segmentation dataset \cite{menze2015brats,bakas2017brats}, supplied as HDF5 volumes of co-registered FLAIR, T1, T1ce, and T2 modalities with tumour masks. We take the FLAIR modality of each non-empty slice, min--max normalized to 8-bit grayscale, giving $831$ non-empty slices in the full HDF5 source; the image-statistical evaluation here uses a 20-slice FLAIR subset for correctness, statistics, and encryption quality, and a full-set run is noted as future work in Section~\ref{sec:limitations}. These exercise the grayscale path and the ROI-selective mode on clinically sensitive content.

All RGB images are handled at 8 bits per channel, and medical slices are converted to 8-bit grayscale, with any 16-bit slices flagged explicitly. For the runtime study we fix square sizes, namely $256^2$, $512^2$, $1024^2$ and $2048^2$, and we never mix resized and original images within a single runtime table.

\subsection{Implementation profiles}

To attribute any speedup to its source, we evaluate six profiles (Online Resource~1, Table~\suptab{implprofiles}). Our prior sequential design (P1) is the reference point. That design is a separate manuscript, currently under review, which shares the goal of authenticated content-aware encryption but reaches it through a 2D-LSCM hyperchaotic map and ciphertext-chained diffusion; the present work shares no text with it and replaces its chaotic scheduling with a standardized keyed derivation, which is what makes the transform parallel; the AEAD-only profile isolates the cost of the standardized core; the CPU profile provides measured practical performance, while the GPU profile gives measured device-level throughput on an NVIDIA RTX~A6000 (Section~\ref{sec:gpu_results}); and the two reduced profiles remove the global mixing pass and replace counter-form with serial diffusion. The Ascon-AEAD128 profile appears in the correctness, test-vector and tamper results, where it is reported separately and never merged with the AES-256-GCM numbers. It is deliberately absent from every throughput table. The only Ascon implementation available to us is the SP~800-232 reference in Python, and timing it on an x86 host would measure that implementation rather than the profile; a constrained-device figure needs a constrained device and an optimized implementation, which we identify as future work in Section~\ref{sec:limitations}.

\subsection{Platform and toolchain}

Online Resource~1, Table~\suptab{setup} records the exact platform; all reported throughput figures refer to it. The shared harness re-implements the baselines under one configuration so that throughput is comparable across schemes rather than quoted from heterogeneous platforms.

\subsection{Timing protocol}\label{sec:timing}

All timing measurements exclude disk I/O, image loading, and result writing. Unless otherwise stated, full-encryption timing includes digest computation, shell schedule derivation, block processing, the global mixing pass, and AEAD wrapping. Timing protocol differs by experiment, and we state which is which rather than claim one discipline for all of them. Repeated measurements go through a common harness that discards warm-up iterations and then reports the median with $Q_1$ and $Q_3$ over the retained runs; this covers throughput against image size, the multi-core arm, the device-shell kernel, the prior-design comparison and the block-count sweep. Two sets are \emph{not} repeated: the per-stage cost decomposition is a single instrumented pass with per-stage timer boundaries inside one encryption call, and the real-mask ROI timings are one measurement per mask with no warm-up. Their captions say so, and no dispersion is reported for them because none was recorded. Where a table mixes a repeated median with unrepeated component rows, the total is labelled a composite estimate rather than an observed latency. The image-statistical tables additionally report the mean and standard deviation (for example Online Resource~1, Table~\suptab{stats}). Per-core cycle counters were not available in the measurement environment, which is why performance is reported as measured throughput and wall-clock time only (Section~\ref{sec:threat}). For the GPU profile (Section~\ref{sec:gpu_results}), host-to-device and device-to-host transfers are timed separately from kernel execution, the device is synchronized before and after each measured region so that asynchronous launches are not counted as compute, and, except where a caption states otherwise, every figure uses warm-up runs followed by the median of several independent runs; the composite-breakdown rows of Table~\ref{tab:gpu_breakdown} are single synchronised measurements and say so. GPU performance is reported as two figures: a kernel-only throughput that times the device shell in isolation, and a \emph{composite} throughput obtained by summing separately timed regions---host-side schedule derivation, host--device transfers, the device shell, and the AEAD wrap. The composite is an estimate assembled from independent measurements, not a single wall-clock timing of one process, and it excludes schedule transfer, digest computation, key separation, and package framing; it is therefore optimistic with respect to a deployed pipeline. 
\section{Results and Discussion}\label{sec:results}

Unless stated otherwise, reported numbers are measured with the reference implementation (NumPy with OpenSSL AES-256-GCM and the Ascon SP~800-232 reference) on the platform of Online Resource~1, Table~\suptab{setup}; measured GPU figures are reported separately on an NVIDIA RTX~A6000 (Section~\ref{sec:gpu_results}). Image-statistical results are reported on all four datasets (Online Resource~1, Table~\suptab{crossdata}). The per-dataset scopes differ and are stated exactly: for UC~Merced the per-image statistics use all 2{,}100 images across the 21 classes; for USC-SIPI they use the 39-image \emph{Miscellaneous} subset of Online Resource~1, Table~\suptab{usc}. CPU/GPU $\Cshell$ equality is verified on every image of all four datasets. Authenticated round trips and tamper rejection are evaluated on the 48-image subset, twelve images per dataset.

The metric definitions and the exact computation protocol---per-channel histograms, the resizing rule, sample sizes, the finite-sample entropy reference, the local-entropy window, the correlation sample count and the chi-square degrees of freedom and threshold---are given in Online Resource~1.

\subsection{Correctness and authentication}

We first establish that the construction is lossless on the authenticated round-trip subset: each of the 48 subset images (twelve per dataset) is encrypted, the package decrypted, and the recovered image compared with the original byte for byte, giving $\mathrm{MSE}=0$, $\mathrm{PSNR}=\infty$, and 100\% byte-level equality (Table~\ref{tab:correctness}). We then test tampering (Table~\ref{tab:tamper}; per-case detail in Online Resource~1, Table~\suptab{tamper_detail}). Every evaluated malformed case was rejected before plaintext release and, where applicable, before any inverse-shell operation, but not all at the same stage: an invalid outer profile identifier or nonce length is rejected during header validation, before a key is derived; a change to the ciphertext, tag, nonce or associated data fails AEAD verification; authenticated-but-semantically-invalid metadata---an unknown version, an out-of-range block count, a disallowed ROI-and-mixing combination, a wrong $\Cshell$ length---is rejected after the tag verifies, during authenticated validation; and a digest mismatch is detected only after the inverse shell has run. The last case is the reason no timing-equivalence claim accompanies the common return value. Replay is not among the experiments. A replayed package is by construction a valid package, so it passes AEAD verification; rejecting it requires receiver state that this prototype does not maintain, and we report no replay result. The freshness field is authenticated as associated data, so a deployment can enforce a sequence or window policy above the cipher, but that policy is neither specified nor evaluated here; the sequence number, timestamp, or frame identifier it would use is authenticated but unchecked in version~2. Every public-field modification evaluated in Table~\ref{tab:tamper} is rejected before any inverse-shell step. A digest inconsistency inside an otherwise authenticated payload would be detected only after inversion, and was not among those modification trials. The block count and mixing flag are part of the authenticated associated data, so modifying either fails AEAD verification rather than being caught only by the final digest check; malformed packages, a missing tag, a truncated or over-long ciphertext, an inconsistent associated-data length, or impossible dimensions, are likewise rejected without executing the inverse shell and without raising an exception. One historical exception is disclosed: the frozen 17~August run recorded an uncaught \texttt{AssertionError} on profile confusion, which the corrected implementation maps to the same public API error value; the archived profile-confusion regression of 20~August 2026 measures the fixed behaviour (outer mismatch, a valid-tag forged-$\mathit{AD}$ package, and a valid-tag \texttt{mix=serial} package all return $\bot$). A package-format audit confirms that the raw digest $D$ never appears in the public fields of the framed package $\langle \mathit{profile}, N, \mathit{AD}, \CAEAD, T\rangle$, whose field boundaries are supplied by the transport framing rather than by concatenation: it is carried only inside the AEAD payload and recovered solely after successful verification, so no digest-level plaintext information is exposed on the wire.

\begin{table}[htbp]
\centering
\setlength{\tabcolsep}{3.5pt}
\footnotesize
\caption{Correctness and tamper rejection. Every image is encrypted, decrypted and compared with the original byte for byte; every package is then modified and re-submitted.}
\label{tab:correctness}
\begin{tabular}{lrrr}
\toprule
Dataset & Images & Exact recovery & Tamper rejected \\
\midrule
Kodak & 12 & 12/12 & 12/12 \\
USC-SIPI & 12 & 12/12 & 12/12 \\
UCMerced & 12 & 12/12 & 12/12 \\
BraTS & 12 & 12/12 & 12/12 \\
\midrule
\multicolumn{4}{@{}p{\dimexpr\linewidth-2\tabcolsep\relax}@{}}{\footnotesize Edge cases (grayscale, RGB, non-divisible length, both AEAD profiles): 4/4 exact.} \\
\bottomrule
\end{tabular}
\end{table}

\begin{table}[tp]
\centering
\footnotesize
\caption{Package-boundary security. Each row is one scripted modification of one field of a single valid package, built from a $128\times128$ plaintext under one key and nonce; each is rejected at the first applicable validation gate, before any plaintext is released. Outer-profile and nonce-length failures reject during header validation; ciphertext, tag, nonce and associated-data modifications fail AEAD verification; authenticated semantic failures reject after the tag verifies but before any inverse transform runs. One package per class makes this a functional regression test, not a statistical security estimate: it shows the boundary holds on every class exercised, not the rate at which it holds. Per-case notes, the unauthenticated-hint controls and the regression provenance are in Online Resource~1, Table~\suptab{tamper_detail}.}
\label{tab:tamper}
\begin{tabular}{>{\raggedright\arraybackslash}p{0.62\linewidth}l}
\toprule
Modified field & Rejected \\
\midrule
ciphertext bit flip & yes \\
tag bit flip & yes \\
nonce modification & yes \\
associated-data edit & yes \\
ciphertext truncation & yes \\
ciphertext overlength & yes \\
AD block-count (nb=) edit & yes \\
AD mixing-flag edit & yes \\
AD dimensions edit & yes \\
profile confusion & yes \\
wrong key & yes \\
\bottomrule
\end{tabular}
\end{table}

\subsection{Histogram, entropy, and correlation}

We report these metrics on the shell output $\Cshell$, because the transmitted AEAD ciphertext is an authenticated byte stream with no natural image dimensions. Their scope is narrow. They characterize the shell transform, an intermediate artifact that is never transmitted, and they answer two questions: whether the scheme reproduces the image-domain behaviour expected of the DNA-cipher family it descends from, and whether the shell is a strong, content-bound transform. They do not measure transmitted-ciphertext security, which rests entirely on the AEAD core. They are image-domain transform diagnostics measured under the shell-only ablation, and their operational meaning is the one set out in Section~\ref{sec:rationale}: $\Cshell$ is what an envelope-stripping fault or the explicit unauthenticated mode exposes (GCM nonce reuse is not such a fault: it leaks keystream relations between the two payloads and enables forgery rather than revealing $\Cshell$ itself), so these statistics quantify the image-domain protection that remains in that event. Within that scope we give histogram uniformity and its chi-square, global and local entropy, and adjacent-pixel correlation in the horizontal, vertical, and diagonal directions, all close to the range expected of a well-mixed cipher; Online Resource~1, Table~\suptab{stats} lists the measured values on the Kodak suite.

\emph{Positioning against reported image-statistical results.} The shell output reaches the near-ideal image-statistical values that recent chaotic and DNA-based image ciphers report on standard test images: global entropy $7.9993$ (ideal $8$), adjacent-pixel correlation below $0.003$ in magnitude (ideal $0$), and differential metrics NPCR ${\approx}99.61\%$ and UACI ${\approx}33.47\%$ against the 8-bit references $99.6094\%$ and $33.4635\%$. These are on par with the entropy-approaching-eight, near-zero-correlation, and near-ideal NPCR/UACI figures reported for recent parallel-DNA and multi-chaotic designs~\cite{paralleldna2023,fastdna2024,wu2023dna,li2025slems,niu2024fourd}: pairing a standardized AEAD layer with counter-form parallelism does not cost image-domain quality, and ARCAE additionally supplies the standardized authentication and algorithm-level parallelism those designs lack (Table~\ref{tab:positioning}).

\subsection{Encryption quality and visual analysis}

\begin{figure*}[t]
\centering
\includegraphics[width=\linewidth]{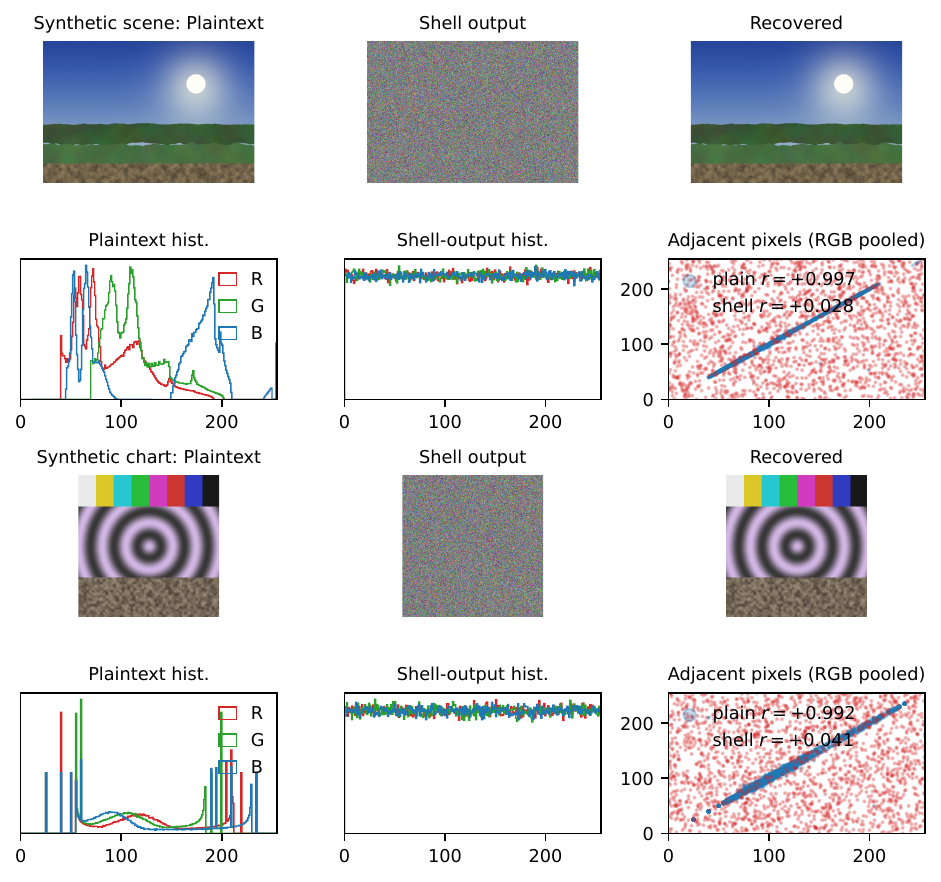}
\caption{Visual analysis on two author-owned demonstration images, encrypted as the packed three-channel stream of Section~\ref{sec:rgb}. Columns show the plaintext, the shell output, the recovered image and the per-channel histograms; Online Resource~1 gives the generation procedure and the numeric values}
\label{fig:visual}
\end{figure*}

Online Resource~1, Table~\suptab{eqmetrics} reports plaintext-versus-$\Cshell$ encryption-quality metrics. These are interpreted differently from the recovery metrics of Table~\ref{tab:correctness}: for decryption correctness the desired result is $\mathrm{MSE}=0$ and $\mathrm{PSNR}=\infty$, whereas for plaintext-versus-cipher comparison, high MSE, high MAE, and low PSNR indicate that the shell output is visually and statistically far from the original image. Across Kodak, USC-SIPI, and UC~Merced the shell produces low PSNR values around $8.5$--$9.0$~dB (and $\approx5.6$~dB on the dark-background BraTS slices, whose large zero-intensity regions sit far from the approximately uniform shell output) with NPCR/UACI deviations close to the 8-bit reference values, supporting the claim that $\Cshell$ behaves as a strong image-domain transform before AEAD wrapping. Figure~\ref{fig:visual} provides visual confirmation on the two author-owned demonstration images: both plaintexts show structured per-channel histograms and strong adjacent-pixel correlation ($r=+0.9966$ and $+0.9923$), whereas the corresponding $\Cshell$ outputs are noise-like with flat histograms in every channel and near-uniform correlation scatters ($+0.0276$ and $+0.0407$), and the recovered images are byte-identical to the originals. The figure illustrates the behaviour; the quantitative claims across the evaluation datasets are those of Online Resource~1, Table~\suptab{crossdata} and Online Resource~1, Table~\suptab{stats}.

\subsection{Differential and key sensitivity}

\begin{figure*}[t]
\centering
\includegraphics[width=0.82\linewidth]{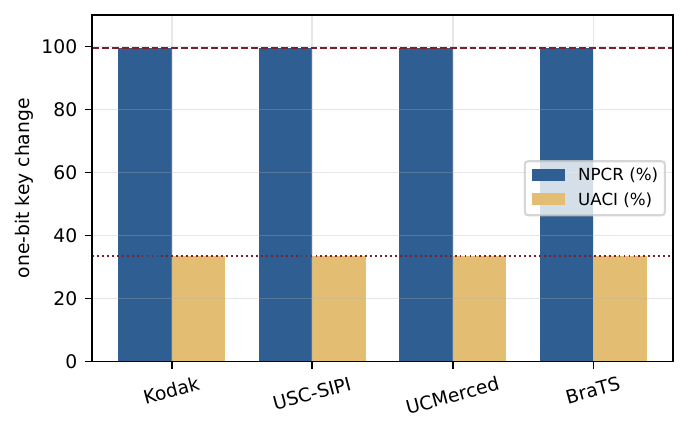}
\caption{Key sensitivity across the four datasets: mean NPCR and UACI between shell outputs produced by two master keys differing in one bit, against the 8-bit reference rates (Online Resource~1, Table~\suptab{keysens})}
\label{fig:keysens}
\end{figure*}

\emph{Plaintext sensitivity} changes one pixel of $P$ by one intensity level, re-encrypts, and compares $\Cshell$ with $\Cshell'$ through NPCR and UACI; because the shell schedule depends on $D=\mathrm{SHA\text{-}256}(P)$, a one-pixel change alters the schedules globally. For this shell-level experiment, the same experimental nonce value is used only to isolate the effect of the plaintext perturbation on the digest-derived schedule; this is a controlled test, not a deployment rule, and in deployment every image uses a fresh profile-specific nonce. \emph{Key sensitivity} flips one bit of $K$ and compares the two outputs. The expected values are $\mathrm{NPCR}\approx 99.6094\%$ and $\mathrm{UACI}\approx 33.4635\%$. On Kodak the measured plaintext-sensitivity values are $\mathrm{NPCR}=99.608\%$ and $\mathrm{UACI}=33.460\%$ (Online Resource~1, Table~\suptab{stats}), and the key-sensitivity values are $\mathrm{NPCR}=99.610\%$ and $\mathrm{UACI}=33.454\%$ (Online Resource~1, Table~\suptab{keysens}), numerically close to the references in these separate runs. To confirm that key sensitivity is not specific to a single dataset, the one-bit key-flip test is repeated over all four datasets; Online Resource~1, Table~\suptab{keysens} reports the mean NPCR and UACI between the two shell outputs $\Cshell$ and $\Cshell'$, which stay at the 8-bit reference values throughout. Fig.~\ref{fig:keysens} illustrates the effect on a representative image: two keys differing in a single bit produce visually independent ciphertexts whose pixel difference is noise-like, whereas decryption under the one-bit-wrong key is rejected by the AEAD layer \emph{before} any inverse shell is attempted, so no image, not even a degraded one, is released. This is the verify-before-inverse behaviour described earlier: key sensitivity at the image layer and key-dependent integrity at the standardized core are obtained together, and the figure's near-ideal difference statistics are a property of the content-aware schedule rather than a claimed source of cryptographic strength.

\subsection{NIST SP~800-22 randomness testing}\label{sec:nist}

The NIST SP~800-22 suite \cite{nist80022} is used only as a statistical randomness check on the shell-output bitstreams, and passing it does not prove cryptographic security; it indicates only that the tested bitstreams do not exhibit the specific defects the suite targets. A fixed 1~MiB pseudorandom plaintext is encrypted repeatedly under fresh nonces and the concatenated shell output is cut into 100 non-overlapping sequences of $10^6$ bits, tested at $\alpha=0.01$ against an intentionally selected subset of ten tests rather than the full battery. Every test exceeds the ${\approx}0.96$ acceptance proportion, and the lowest uniformity $p$-value clears the $P_T\ge 0.0001$ threshold by roughly $590\times$. Online Resource~1, Table~\suptab{nist} gives the per-test pass proportion and uniformity $p$-value, the exact construction of the material, and the five tests that were not run.

Robustness under cropping and noise, and the structured-input sanity checks, are reported in Online Resource~1; both are implementation diagnostics rather than claims about the framed package, whose security rests on the AEAD core.

\subsection{Throughput and scalability}

\begin{figure*}[t]
\centering
\includegraphics[width=0.82\linewidth]{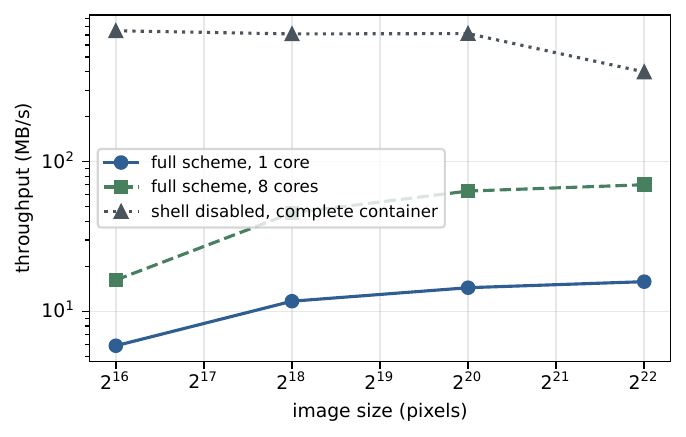}
\caption{Encryption throughput against image size, $256^2$ to $2048^2$: the full scheme single-core and multicore, and the AEAD-only container (Table~\ref{tab:runtime_size})}
\label{fig:scaling}
\end{figure*}

Table~\ref{tab:runtime_size} reports encryption throughput across image sizes, Table~\ref{tab:speedup_paper3} compares throughput with our prior sequential design, and Table~\ref{tab:cpb} places the standardized AEAD primitives beside the complete construction in MB/s under the shared harness. Figure~\ref{fig:scaling} plots throughput against image size from $256^2$ to $2048^2$; Table~\ref{tab:gpu_cpuvsgpu} confirms that the same throughput holds on the four evaluation datasets rather than only on synthetic images, and Table~\ref{tab:ablation} reports full-pipeline CPU throughput for each shell configuration. The primary parallelism result is self-relative and independently checkable: under the shared harness the scheme reaches $15.8$~MB/s on one core at $2048^2$ and $70.1$~MB/s on eight, a $4.44\times$ gain over its own single-core figure. As a secondary comparison against our prior sequential design---an unpublished manuscript from an overlapping author group, disclosed in the declarations, re-measured here at $1.8$~MB/s---those figures correspond to $8.8\times$ and $39\times$. The self-relative number is the one that matters for the claim of this paper: the prior design admits no parallelism \emph{within} an image, because its diffusion is chained through the preceding ciphertext block; additional cores can only be occupied by encrypting separate images, which any stateless per-frame cipher permits and which does not shorten the latency of a single frame. Counter-form scheduling turns the work inside one image into independent per-block tasks, so the speedup applies to single-frame latency rather than only to batch throughput. Parallel speedup rises with image size, from $2.75\times$ at $256^2$ to $4.44\times$ at $2048^2$ (Table~\ref{tab:runtime_size}), as the fixed cost of dispatch is amortised over more data.

The absolute figures deserve to be stated plainly rather than left for the reader to infer. On the same host the standardized AEAD primitives reach $2.39$--$7.47$~GB/s for AES-256-GCM and $0.85$--$3.23$~GB/s for ChaCha20-Poly1305 (Table~\ref{tab:cpb}), two orders of magnitude above the full scheme. The gap is the content-keyed shell. On a single CPU core the image-domain transform itself accounts for $87.2\%$ of encryption time and schedule derivation for $9.2\%$ (Table~\ref{tab:breakdown}, a separate profiling run whose total of $187.8$~ms corresponds to $16.8$~MB/s against the $14.4$~MB/s of Table~\ref{tab:runtime_size}; the two are different timing runs with different repetition counts, and Table~\ref{tab:runtime_size} is the authoritative full-scheme figure), because each block draws its substitution keys, mask and permutation keys from separate keyed calls but the substitution, permutation and mixing then touch every byte. The balance reverses once the device takes the transform: on the GPU path the same derivation, still on the host, becomes $86.5\%$ of the composite total (Table~\ref{tab:gpu_breakdown}). This is the price of reproducible content-aware keying and region-of-interest operation, neither of which a generic AEAD provides. It is also the natural subject of future work, an engineering matter rather than a structural one: the derivation is embarrassingly parallel across blocks and is not bound by any dependency in the construction.

\begin{table*}[tp]
\centering
\footnotesize
\setlength{\tabcolsep}{4pt}
\caption{Standardized AEAD baselines measured on the same host over the same inputs. The scopes differ and the difference matters: the two baseline columns time the bare library primitive on a byte buffer, whereas the ratio column has the full scheme in its denominator and therefore times the complete container, including the plaintext digest, the KMAC key split, schedule derivation, the image-domain shell, associated-data framing and packaging. For the container path with the shell disabled but every other stage intact, see the AEAD-only column of Table~\ref{tab:runtime_size}, which is roughly an order of magnitude below the bare primitive for that reason. The two tables are separate timing runs whose medians are numerically close; no cross-run dispersion is reported. The complete construction is timed once, in Table~\ref{tab:runtime_size}, and the ratio here is computed against that figure.}
\label{tab:cpb}
\begin{tabular}{lrrr}
\toprule
Image size & AES-256-GCM & ChaCha20-Poly1305 & Ratio, GCM to full scheme \\
\midrule
256x256 & 2386.0 & 849.6 & 404$\times$ \\
512x512 & 7104.2 & 2562.5 & 607$\times$ \\
1024x1024 & 6476.7 & 2469.6 & 450$\times$ \\
2048x2048 & 7468.0 & 3225.1 & 473$\times$ \\
\bottomrule
\end{tabular}
\end{table*}

\begin{table}[htbp]
\centering
\setlength{\tabcolsep}{3.5pt}
\footnotesize
\caption{Per-stage cost of encryption on a single CPU core at $1024\times1024$ RGB, from a single instrumented pass (one run, no warm-up, per-stage timer boundaries inside the encryption call; timer overhead included). It is a decomposition aid, not a timing series: no dispersion accompanies it, so its implied total (about 16.8~MB/s) should not be compared against the repeated-run medians of Table~\ref{tab:runtime_size} (14.4~MB/s at this size), whose protocol section states runs and warm-up. The rows partition the measured total: the residual is the image-domain shell (substitution and mask, permutation, butterfly mixing), not separately instrumented in this build. On the CPU the shell dominates; on the GPU path the device removes the shell cost and derivation becomes the bottleneck (Table~\ref{tab:gpu_breakdown}).}
\label{tab:breakdown}
\begin{tabular}{lrr}
\toprule
Stage & Time (ms) & Share (\%) \\
\midrule
Plaintext digest & 2.634 & 1.4 \\
Key split & 0.016 & 0.0 \\
Schedule derivation & 17.281 & 9.2 \\
AEAD core & 4.167 & 2.2 \\
Image-domain shell (residual) & 163.723 & 87.2 \\
\midrule
\textbf{Measured total} & \textbf{187.821} & \textbf{100.0} \\
\bottomrule
\end{tabular}
\end{table}

\begin{table*}[tp]
\centering
\footnotesize
\caption{Encryption throughput of the full scheme against image size, measured on the platform of Online Resource~1, Table~\suptab{setup}. Single core and all eight cores are the same code path; the AEAD-only column is the complete container with the shell disabled, so it still carries the digest, key split, associated-data framing and packaging, and is therefore well below the bare-primitive figures of Table~\ref{tab:cpb}. The difference between this column and the full-scheme columns is what the shell costs. The AEAD-only column is measured through a non-normative baseline API: it is not an ARCAE~v2 wire configuration, which always applies the shell.}
\label{tab:runtime_size}
\begin{tabular}{lrrrrr}
\toprule
Image size & Bytes & 1 core (MB/s) & 8 cores (MB/s) & Scaling & AEAD only (MB/s) \\
\midrule
$256 \times 256$ RGB & 196,608 & 5.9 & 16.2 & 2.75$\times$ & 747.6 \\
$512 \times 512$ RGB & 786,432 & 11.7 & 45.5 & 3.89$\times$ & 711.8 \\
$1024 \times 1024$ RGB & 3,145,728 & 14.4 & 63.6 & 4.42$\times$ & 715.6 \\
$2048 \times 2048$ RGB & 12,582,912 & 15.8 & 70.1 & 4.44$\times$ & 396.8 \\
\midrule
\multicolumn{6}{@{}p{\dimexpr\linewidth-2\tabcolsep\relax}@{}}{\footnotesize Every entry is a median after warm-up: 10 timed runs for the single-core and AEAD-only columns, 3 for the eight-core column. Dispersion is largest at the smallest sizes, where dispatch cost dominates: the interquartile range reaches 32\% of the median on one core and 78\% on eight. At $2048 \times 2048$, from which the headline speedups are taken, it is 0.2\% and 7.0\% respectively. The scaling column inherits the dispersion of its inputs and is least reliable in the first two rows.} \\
\bottomrule
\end{tabular}
\end{table*}

\begin{table*}[tp]
\centering
\footnotesize
\caption{Throughput against our prior sequential content-aware design, re-implemented and re-measured in this harness on the same host, so the comparison is like for like. GPU rows are given for context: the kernel-only figure times the device transform in isolation with its operands already resident, while the composite row sums separately timed components: host derivation, an image-only transfer, the device stage, the return transfer and the AEAD wrap. Schedule transfer appears in none of them, so the composite is not end-to-end Algorithm~\ref{alg:enc} throughput.}
\label{tab:speedup_paper3}
\begin{tabular}{llrr}
\toprule
Scheme & Timing scope & Throughput (MB/s) & Speedup \\
\midrule
Our prior sequential design & full pipeline, 1 core & $\approx$1.8 & 1.0$\times$ \\
Proposed, 1 core & full pipeline & 15.8 & 8.8$\times$ \\
Proposed, 8 cores & full pipeline & 70.1 & 38.9$\times$ \\
\midrule
Proposed, GPU & kernel-only & 780.5 & --- \\
Proposed, GPU & composite of timed components & 42.4 & --- \\
\bottomrule
\end{tabular}
\end{table*}

Dataset-level throughput is reported in Table~\ref{tab:gpu_cpuvsgpu}, per-configuration full-pipeline throughput in Table~\ref{tab:ablation}, and the standardized-AEAD baselines in Table~\ref{tab:cpb}.

\subsection{GPU and SIMD suitability analysis}

The per-stage cost breakdown of Table~\ref{tab:breakdown} characterizes how each stage maps to data-parallel hardware, a mapping that the measured GPU results of Section~\ref{sec:gpu_results} confirm. Key splitting and the SHA-256 digest are small (together under 3\% of encryption time), and the digest is a single-pass hash that overlaps I/O. The remaining cost sits in per-block stages that are independent across blocks and bytes and carry no cross-block dependency: the counter-form KMAC256 schedule derivation, which Table~\ref{tab:breakdown} measures at $9.2\%$, and the image-domain transform itself, which accounts for the $87.2\%$ residual. The build does not instrument the substitution, permutation and mixing separately, so we do not attribute shares to them individually. The global mixing pass is synchronization-bounded rather than fully independent: it executes in $\log_2 n_b$ rounds, and within each round all disjoint block pairs are processed in parallel. The AEAD wrap is already a counter-mode primitive at AES-NI speed (1--3\%).

Two properties make these dominant stages favorable for GPU and SIMD execution. First, their structure suggests memory-bandwidth-bound rather than compute-bound behaviour---a hypothesis, since no vendor-profiler pass was run: the DNA stage is a byte-wise lookup into a $256\times256$ substitution table that fits in GPU shared or constant memory (64~KB), and the block permutation is a contiguous per-block gather that is laid out for coalesced global-memory access, though coalescing was not confirmed with a profiler. Second, the per-block independence provides ample occupancy, since blocks map to thread blocks and bytes to threads with no serializing chain. These observations indicate that the shell is structurally suitable for GPU/SIMD execution, with a profile comparable to other memory-bound chaotic kernels reported on GPUs~\cite{bezerra2024singlekernel}; the measured device results in Section~\ref{sec:gpu_results} confirm this, and further show that the present throughput limit lies in the host-side schedule derivation rather than in the device shell.

\subsection{Measured GPU acceleration}\label{sec:gpu_results}

This subsection reports the measured GPU evaluation; Online Resource~1 gives the platform, library versions and timing protocol.

All GPU timings exclude image loading and disk I/O, and follow the protocol of

The harness implements ten experiments in four groups, all sharing one shell code path; Online Resource~1 lists them and states the timed region of each.

\emph{Correctness, integrity, and equivalence.} Across all four datasets the GPU path produces a pre-AEAD $\Cshell$ that matches the CPU reference byte-for-byte on all $2183$ images (Table~\ref{tab:gpu_cpuvsgpu}); the ten package-modification classes are each rejected at the first applicable validation gate, before any inverse shell runs (Table~\ref{tab:tamper}); and the image-domain statistics of the GPU-produced $\Cshell$ are numerically close to the CPU reference in these separate runs (Online Resource~1, Table~\suptab{gpu_equiv}). Moving the shell to the device changes performance, not behaviour.

\begin{figure*}[tbp]\centering
\includegraphics[width=0.85\linewidth]{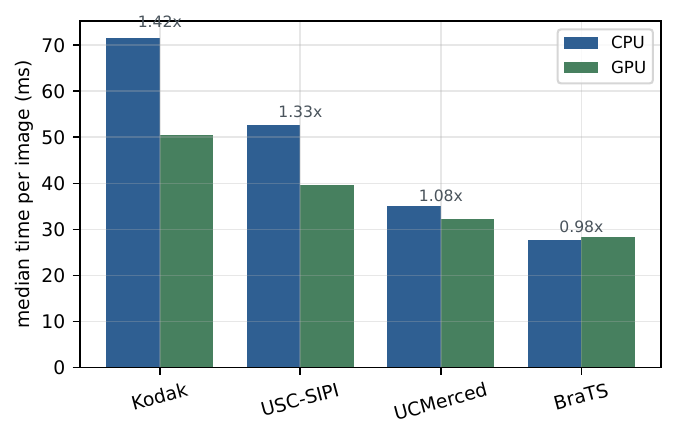}
\caption{Median encryption time per image on the CPU and GPU back-ends across the four datasets, with the speedup above each pair (Table~\ref{tab:gpu_cpuvsgpu})}
\label{fig:cpu_vs_gpu}
\end{figure*}

\emph{CPU versus GPU.} Table~\ref{tab:gpu_cpuvsgpu} places the two back-ends side by side on identical inputs, and Figure~\ref{fig:cpu_vs_gpu} shows the same comparison per dataset. Two results matter, and they point in opposite directions.

The first is that the transform itself is strongly GPU-friendly. Kernel-only throughput rises from $67.7$~MB/s at $256^2$ to $780.5$~MB/s at $2048^2$ (Online Resource~1, Table~\suptab{gpu_throughput}), roughly $50\times$ a single CPU core at the largest size, and it keeps rising with image size because the work is a fixed number of data-parallel rounds over more data. Every byte of the shell output $\Cshell$ is identical to the CPU reference on all $2183$ images of all four datasets, so the acceleration costs nothing in reproducibility.

The second is that this does not currently translate into a wall-clock win. Table~\ref{tab:gpu_breakdown} shows why: at $2048^2$ the device transform takes $16.1$~ms while deriving the per-block schedules on the host takes $256.8$~ms, some $86.5\%$ of the composite total. Host-to-device and device-to-host transfers together account for under $1\%$. The $42.4$~MB/s figure is therefore not a statement about the GPU at all; it is the host derivation cost with a fast transform attached. We are deliberate about what it is: the stages of Table~\ref{tab:gpu_breakdown} are timed separately and summed, the host-to-device row covers the image buffer alone, and the transfer of the schedule material in Online Resource~1, Table~\suptab{gpu_ledger} falls in no timed region. It is a five-component composite estimate, not an end-to-end run of Algorithm~\ref{alg:enc}, and it sits below the $70.1$~MB/s the same host reaches on eight CPU cores. One cross-table comparison should not be attempted: the $17.3$~ms schedule figure of Table~\ref{tab:breakdown} at $1024^2$ and the $256.8$~ms figure here at $2048^2$ come from different harnesses with different timers---a single instrumented CPU pass there, and the single host-derivation measurement recorded by the GPU harness here---so their $14.9\times$ ratio is not a scaling measurement and should not be read as one. We do not substitute another figure for it: a controlled re-measurement of the derivation at both sizes on the platform of Online Resource~1, Table~\suptab{setup} is not in the archived run, and the released harness is the place to reproduce it. What the specification supports is the asymptotic statement of Section~\ref{sec:complexity}, that schedule derivation is $\Theta(L)$ work.

We report this rather than quoting the kernel figure alone, because the distinction is the practically important one and it identifies exactly where the remaining work lies. The derivation is per-block and independent, so nothing in the construction prevents it from moving onto the device or being pipelined against it; that it currently runs on the host is a property of this implementation, not of the design. Until it does, the GPU path is the right choice for kernel-bound and batched workloads, and the multi-core CPU path is the right choice for single-frame latency.

\begin{table*}[tp]
\centering
\footnotesize
\caption{CPU and GPU compared on the same host and the same images. Both back-ends produce a byte-identical shell output on every image of every dataset, compared before AEAD wrapping, so the image-statistical columns agree exactly and the comparison is purely one of cost. The authenticated packages themselves differ, since each carries its own fresh nonce.}
\label{tab:gpu_cpuvsgpu}
\begin{tabular}{lrrrrrl}
\toprule
Dataset & Images & CPU (ms) & GPU (ms) & Speedup & Entropy & Byte-identical \\
\midrule
Kodak & 24 & 71.7 & 50.6 & 1.42$\times$ & 7.9993 & 24/24 \\
USC-SIPI & 39 & 52.7 & 39.7 & 1.33$\times$ & 7.9985 & 39/39 \\
UCMerced & 2100 & 35.0 & 32.3 & 1.08$\times$ & 7.9972 & 2100/2100 \\
BraTS & 20 & 27.8 & 28.4 & 0.98$\times$ & 7.9972 & 20/20 \\
\midrule
\textbf{All} & \textbf{2183} & & & & & \textbf{2183/2183} \\
\bottomrule
\end{tabular}
\end{table*}

\emph{Design validation and ROI.} The mixing ablation (Online Resource~1, Table~\suptab{gpu_ablation}) substantiates the central architectural claim, and it does so through the property that matters rather than through throughput. The three arms are descriptively near-identical in these runs, entropy $7.9993$ and NPCR within $0.003$ percentage points across omitted, serial and butterfly mixing, so the choice of mixing costs nothing in the image domain. What separates them is structure: serial mixing chains block $i$ to block $i-1$, which prevents concurrent execution of the \emph{mixing stage} across blocks, whereas butterfly mixing reaches the same statistics in $\log_2 n_b$ rounds whose operations within a round are mutually independent. The distinction is confined to that stage: the indexed schedules remain independently derivable in both arms, so serial mixing has a block-dependency depth of $\Theta(\nb)$ rather than the $\Theta(L)$ of a byte-chained design. Serial mixing is also the slower of the two even when run sequentially ($67.0$~ms against $63.2$~ms). It is therefore the parallelism, not any statistical advantage, that the design buys, which is exactly what Theorem~\ref{thm:depth} asserts and what the single-frame multicore scaling of Section~\ref{sec:results} confirms. The two-device measurement of Section~\ref{sec:multigpu} is not evidence for it: batching independent frames requires only per-frame independence, which any stateless cipher provides.

Device memory on the tested board is modest (Online Resource~1, Table~\suptab{gpu_memory}), and should not be generalized to constrained accelerators: the recorded pre-schedule snapshot is $36.0$~MB for a $2048^2$ RGB frame, covering the image buffer alone. It was taken before any schedule material reached the device and is therefore not the working-set figure; the buffer ledger of Online Resource~1, Table~\suptab{gpu_ledger} gives $151.2$~MB as the calculated minimum resident set for the same frame once schedules are present. That $151.2$~MB is modest on the tested $47.4$~GB A6000 and should not be generalized to constrained accelerators; the admissible batch depth follows from the ledger figure and not from the snapshot. Transfers are correspondingly cheap at $0.93$~ms in and $1.15$~ms out. Together with the breakdown of Table~\ref{tab:gpu_breakdown} this places the current implementation firmly in the schedule-bound regime rather than a memory- or bandwidth-bound one.

ROI-selective operation applies the full shell only inside an authenticated region. On the device, ten real BraTS tumour masks spanning $9.4$--$34.4\%$ coverage are all recovered exactly, at $9.6$--$11.3$~ms per frame; these values describe the archived real-mask run and are not directly comparable with the controlled coverage sweep, which was timed in a different context (Online Resource~1, Table~\suptab{gpu_roi}). The CPU sweep over synthetic coverage (Table~\ref{tab:roi}) shows where the saving comes from: cost grows monotonically with covered blocks, from $30.0$~ms at zero coverage to $74.4$~ms at full coverage, a $2.60\times$ span, with recovery exact at every level. This is the operating mode most aligned with the medical and surveillance edge pipelines the design targets.

\begin{table}[htbp]
\centering
\setlength{\tabcolsep}{3.5pt}
\footnotesize
\caption{Region-of-interest operation against coverage. Work outside the region skips both the permutation and its schedule derivation, so cost falls as coverage falls; recovery stays exact throughout. The denominator of the speedup column is the full-frame configuration at 78.2~ms, which permutes every block and also runs the global mixing pass. Two effects therefore enter that column and should not be read as one: unflagged blocks skip the permutation, and ROI mode additionally requires the mixing flag to be \texttt{none} (Algorithm~\ref{alg:enc}), so every row drops the mixing pass as well. That is why the $100\%$ row reads $1.05\times$ rather than $1.00\times$ although it permutes the same blocks as the baseline: the residual is the mixing pass.}
\label{tab:roi}
\begin{tabular}{rrrrl}
\toprule
Coverage (\%) & Blocks & Time (ms) & Speedup & Exact \\
 & & & vs.\ full frame &  \\
\midrule
0.0 & 0 & 30.0 & 2.60$\times$ & yes \\
5.0 & 26 & 32.0 & 2.44$\times$ & yes \\
10.0 & 51 & 33.9 & 2.31$\times$ & yes \\
25.0 & 128 & 40.2 & 1.94$\times$ & yes \\
50.0 & 256 & 50.3 & 1.55$\times$ & yes \\
75.0 & 384 & 63.5 & 1.23$\times$ & yes \\
100.0 & 512 & 74.4 & 1.05$\times$ & yes \\
\bottomrule
\end{tabular}
\end{table}

\subsection{Scaling across devices}\label{sec:multigpu}

The properties argued for in Section~\ref{sec:hpdc} are ultimately claims about how the work decomposes, and a second device is the most direct test of them. Table~\ref{tab:multigpu} reports data-parallel scaling over $200$ independent pre-scheduled device-shell frames of $1024\times1024\times3$ across the node's two RTX~A6000 devices---the timed region begins after schedule derivation and excludes the AEAD wrap and packaging, so these are independent pre-scheduled device-shell frames, not an end-to-end authenticated pipeline.

Aggregate throughput rises from $238.8$~MB/s on one device to $460.5$~MB/s on two, a $1.93\times$ speedup at $96.4\%$ efficiency, with per-frame median latency essentially unchanged. The efficiency is high because each frame is an independent framed package: its tag covers only its own payload and no state is shared with any other frame, so the two devices exchange nothing and need no barrier between them; the residual $3.6\%$ was not separately measured, and host-side dispatch is the plausible but unverified explanation. We do not claim this as evidence for the construction. Any cipher that keeps no state across frames scales the same way here, including the sequential design of our prior work, whose chaining is internal to a frame and therefore no obstacle to running two frames at once.

We are careful about what this does and does not show. The frames are independent, so this is batch-level scaling: any stateless per-frame cipher could distribute independent frames across two devices in the same way, and the measurement is therefore not evidence unique to the butterfly coupling. What it establishes is the negative that matters for deployment---the framed package is self-contained, so the specification imposes no cross-frame coordination. The within-frame claim rests on the span bound of Theorem~\ref{thm:depth} and the single-frame multicore measurements of Table~\ref{tab:runtime_size}, not on this table, whose timed region excludes the AEAD wrap and packaging entirely.

\begin{table*}[tp]
\centering
\footnotesize
\caption{Where the time goes on the GPU path, at $2048\times2048$ RGB. The device transform is a small fraction of the total: the cost is dominated by deriving the per-block schedules on the host, which is the same work the CPU path performs and is the reason composite GPU throughput sits below the multi-core CPU figure. The device row is the median of ten synchronized runs of the transform with its operands already resident (the kernel-only device table of the main text); the remaining rows are single measurements on the same host. The host-to-device row covers the image buffer alone.}
\label{tab:gpu_breakdown}
\begin{tabular}{lrr}
\toprule
Stage & Time (ms) & Share (\%) \\
\midrule
host schedule derivation & 256.83 & 86.5 \\
host to device & 0.93 & 0.3 \\
device shell kernel & 16.12 & 5.4 \\
device to host & 1.15 & 0.4 \\
aead wrap & 21.86 & 7.4 \\
\midrule
\textbf{Composite total} & \textbf{296.88} & \textbf{100.0} \\
\midrule
\multicolumn{3}{@{}p{\dimexpr\linewidth-2\tabcolsep\relax}@{}}{\footnotesize Sum of the timed regions: 296.9~ms, 42.4~MB/s. The rows are timed separately and summed, so this is a composite of components rather than one end-to-end run. Each component row is a single timed measurement with an explicit synchronise, without warm-up or repetition (the harness records one pass for this table; the kernel-only figures elsewhere use warm-up and medians), and the transfer of the schedule material (Online Resource~1, Table~\suptab{gpu_ledger}) falls in no timed region.} \\
\bottomrule
\end{tabular}
\end{table*}

\begin{table*}[tp]
\centering
\footnotesize
\caption{Batch throughput of the device shell across two devices, with schedules precomputed on the host. The timed region begins after the per-block schedules exist and covers the host-to-device transfer of the frame and its schedules ($34.7$~MB per $1024^2$ frame), the device shell, and the return transfer; host schedule derivation, which Table~\ref{tab:breakdown} measures at $17.28$~ms for this size, is outside it. The figures therefore describe batch concurrency over independent frames and not an end-to-end authenticated pipeline: a cipher that is sequential within a frame could distribute independent frames the same way. What they do show is that the timed device-shell region scales; the AEAD wrap and packaging lie outside it, so this table says nothing about their cost, and per-frame independence is a property of the specification rather than a finding here. The residual $3.6\%$ was not decomposed; host dispatch is a plausible but unverified contributor.}
\label{tab:multigpu}
\begin{tabular}{crrrrrrr}
\toprule
GPUs & Aggregate (MB/s) & Frames/s & Speedup & Efficiency (\%) & p50 (ms) & p95 (ms) & p99 (ms) \\
\midrule
1 & 238.8 & 75.9 & 1.000$\times$ & 100.0 & 13.08 & 14.10 & 14.99 \\
2 & 460.5 & 146.4 & 1.928$\times$ & 96.4 & 13.38 & 15.74 & 16.37 \\
\bottomrule
\end{tabular}
\end{table*}

\emph{Positioning against GPU throughput in the literature.} These device figures sit well below the headline numbers reported for other GPU ciphers, which is worth stating plainly. Unauthenticated single-kernel chaotic ciphers reach $130$--$250$~GB/s on commodity GPUs~\cite{bezerra2024singlekernel}, an optimized GPU AES implementation exceeds $870$~Gbps ($\approx109$~GB/s)~\cite{tezcan2021gpuaes}, and GPU-accelerated batch frameworks report comparable orders of magnitude~\cite{bahaaldin2026gpu}; the proposed shell's $0.78$~GB/s kernel-only and $42$~MB/s composite figures are far lower. The comparison is not on equal terms, however. Those designs are unauthenticated and not content-aware: none carries a per-image, digest-derived schedule, whereas in ARCAE that schedule, intrinsic to reproducible content-awareness, is computed by a host-side counter-form KMAC256 derivation and accounts for $86.5\%$ of the measured time (Table~\ref{tab:gpu_breakdown}). The device shell that the parallel-depth result concerns is $5.4\%$ of the time and already reaches $780$~MB/s in a portable PyTorch dispatch rather than a hand-optimized CUDA kernel. The contribution here is therefore not raw GPU throughput but the combination of standardized authentication, reproducible content-aware keying, and algorithm-level parallelism in a single construction (Table~\ref{tab:positioning}); the measured kernel-only scaling confirms that the parallelism is real, and a device-side schedule kernel, left to future work, is the route to closing the remaining throughput gap.

\subsection{Ablation study}

Table~\ref{tab:ablation} isolates the contribution of each component across four arms: AEAD only with the shell disabled, shell plus AEAD without the global mixing pass, shell plus AEAD with serial diffusion in place of the butterfly, and the full scheme. It shows what each layer costs and what it changes. The mixing pass does not improve the image-domain statistics: Online Resource~1, Table~\suptab{gpu_ablation} puts the three arms at the same entropy, with NPCR and UACI differing in the third decimal, so the pass is chosen for its structure, an invertible coupling of logarithmic depth, and not for a measured statistical gain. For the AEAD-only configuration, ciphertext bytes are reshaped to the original image dimensions only to compute the image-statistical baselines in Table~\ref{tab:ablation}; these values serve only as a reference baseline and are not interpreted as image-domain diffusion behaviour for AEAD-only encryption. The dataset-level results make the contributions explicit, and one of them is negative. The first arm of Table~\ref{tab:ablation} disables the shell; in that configuration the reference implementation leaves $\Cshell$ equal to the input buffer, so its intermediate entropy of $7.2080$ is the entropy of the plaintext and not of any ciphertext. The column that describes what actually travels is the transmitted one, and there the AEAD ciphertext reaches $7.9998$ whether the shell runs or not. We state the consequence plainly: the shell does not improve the image-domain statistics of the framed package. Under the AEAD security assumption the transmitted ciphertext is already computationally indistinguishable from random to a nonce-respecting adversary, and the measured entropy is an implementation diagnostic rather than evidence for that claim. Its role is the one claimed in Section~\ref{sec:threat}, reproducible content-aware keying and region-selective work under a single tag, not additional statistical strength on the wire. Within the shell the three mixing arms are descriptively similar in the reported runs, all reaching $7.9993$ on the intermediate buffer. Global mixing therefore does not carry the image-domain statistics on these datasets: the keyed substitution and permutation already do. What separates the mixing arms is structure and cost. Serial mixing chains block $i$ to block $i-1$, so the mixing stage cannot run concurrently across blocks---the indexed schedules remain independently derivable either way---and it is in addition the slowest arm at $68.0$~ms; butterfly mixing reaches the same statistics in $\log_2 n_b$ rounds that are mutually independent within a round, at $63.9$~ms. The butterfly design is chosen for that structural property rather than for any statistical advantage, which is what shortens the critical path \emph{within} one frame and yields the multi-core scaling of Section~\ref{sec:results}; the multi-device batching of Section~\ref{sec:multigpu} needs only per-frame independence, which any stateless cipher provides.

\begin{table*}[tp]
\centering
\footnotesize
\caption{What each layer costs, and what it changes. The shell-disabled arm is measured through a non-normative baseline API and is not an ARCAE~v2 wire configuration. Measured on the CPU reference over six Kodak images resized to a maximum side of 512. Online Resource~1, Table~\suptab{gpu_ablation} reports the three mixing arms again over a separate eight-image run with NPCR and UACI, so the two sets of timings come from separate runs and are descriptively close, with no dispersion reported and no inferential comparison made, while the image-statistical columns are deterministic functions of the same byte arrays. The \emph{intermediate} column is the entropy of the shell output $\Cshell$, which is an internal buffer; the \emph{transmitted} column is the entropy of the AEAD ciphertext that actually travels on the wire. The first arm runs the AEAD core with the shell disabled, in which case $\Cshell$ is the unmodified input buffer, which is why its intermediate entropy is that of the plaintext. The measured AEAD-ciphertext entropy is ${\approx}7.9998$~bits/byte in every arm, with or without the shell, so the shell does not improve the statistics of the transmitted package and is not included for that purpose. Computational indistinguishability is not shown by that measurement: it follows from Theorem~\ref{thm:inherit} under the stated AEAD assumptions.}
\label{tab:ablation}
\begin{tabular}{lrrrr}
\toprule
Configuration & Time (ms) & Throughput (MB/s) & Intermediate $H(\Cshell)$ & Transmitted $H(C_{\mathrm{AEAD}})$ \\
\midrule
no-shell pre-AEAD buffer & 1.1 & 728.3 & 7.2080 & 7.9998 \\
shell, no mixing & 61.7 & 12.7 & 7.9993 & 7.9998 \\
serial ablation (non-normative) & 68.0 & 11.6 & 7.9993 & 7.9998 \\
full (butterfly) & 63.9 & 12.3 & 7.9993 & 7.9998 \\
\bottomrule
\end{tabular}
\end{table*}

\subsection{Block size, memory, and ROI-selective operation}

The shell uses $n_b$ fixed-size blocks (default $n_b=512$, giving block length $B=\lceil L/n_b\rceil$ bytes and $R=\log_2 n_b=9$ mixing rounds); the same setting is used for Kodak, UC~Merced, and BraTS, and version~2 admits only power-of-two block counts, so every round pairs every block and no padding of the block array arises. Algorithms~\ref{alg:enc} and~\ref{alg:dec} reject any other $n_b$ before deriving a schedule. Online Resource~1, Table~\suptab{blocksize} shows that image-statistical behaviour is essentially insensitive to the block count across the full range measured, $n_b=64$ to $2048$: entropy stays at $7.9998$ and NPCR and UACI stay in their expected ranges, while measured throughput varies non-monotonically with the block count between $12.1$ and $18.3$~MB/s, with the lowest value at $n_b=2048$ and no clean trend in between, so we do not read a monotone relationship into it; recovery is exact in every case.

Online Resource~1, Table~\suptab{memory} reports peak resident memory for the portable NumPy reference. The footprint is a near-constant ${\approx}38\times$ the image size, for the reasons set out in Section~\ref{sec:complexity}. The largest case measured, $2048^2$ RGB, peaks at $456$~MB, acceptable for a gateway-class host and clearly oversized for a microcontroller-class node; the constrained profile accordingly targets small frames (Section~\ref{sec:limitations}).

The architecture supports ROI-selective shell intensity: the full shell is applied inside an authenticated region of interest, while non-ROI blocks receive a lighter DNA-only schedule, and the AEAD tag still authenticates the entire package. Table~\ref{tab:roi} reports a controlled demonstration on the grayscale path with a representative centered ROI mask; because the ROI geometry is carried in the authenticated, encrypted payload (Section~\ref{sec:order}), the specific mask source does not affect the mechanism. At $25\%$ ROI coverage, applying the costly permutation only inside the ROI gives a $1.94\times$ encryption speedup over the full shell (Table~\ref{tab:roi}), with exact recovery at every coverage level in that sweep. Both ROI and background regions retain high ciphertext entropy, because non-ROI content is still protected by the keyed substitution and the AEAD core; the shell simply concentrates the heavier image-domain diffusion inside the ROI.

A complementary run replaces the representative mask with the \emph{real} BraTS21 tumour masks, executed through the version-2 ROI path: the canonical $G_{\mathrm{ROI}}$ bitmap, permutation \emph{and} permutation-schedule derivation skipped outside tumour blocks, and mixing disabled by the mode. Ten masks are processed, and all ten recover exactly (Online Resource~1, Table~\suptab{gpu_roi}). Rasterised to block granularity the tumour regions cover $9.4$--$34.4\%$ of the frame, $21.9\%$ on average, at $9.6$--$11.3$~ms per slice; the correctness and tamper experiment covers the BraTS subset separately, where every slice is recovered byte-exactly and every tampered package rejected (Table~\ref{tab:correctness}). Because masks are rasterised to blocks, disconnected tumour regions need no shape vocabulary on the wire, and the coverage figures are platform-independent.
The block-granular dilation also makes the ROI privacy statement precise: what the shell treats as region of interest is the set of $B$-byte blocks touching the mask, and the geometry field itself stays inside the encrypted payload at a fixed 66 bytes.

\subsection{Discussion}

The results support the paper's message: the proposed scheme preserves the image-encryption statistical behaviour of chaos- and DNA-based ciphers, yet unlike most of them it authenticates the package and removes the algorithmic dependency that prevents parallel execution, with demonstrated multicore CPU scaling and a measured GPU implementation that accelerates the data-parallel shell to a kernel-only $780$~MB/s (Section~\ref{sec:gpu_results}). Because the cipher is authenticated, the correct response to a modified ciphertext is rejection rather than degraded recovery: the authenticated default turns away a damaged package outright instead of releasing a degraded image, and the relevant robustness in that mode is the tamper and truncation rejection reported above. The shell-level tolerance to occlusion, clipping, and noise, the property that unauthenticated chaos ciphers advertise, is characterized only as an informative non-adversarial experiment in the harness and forms no part of the security claims.

\FloatBarrier
\section{Limitations}\label{sec:limitations}

The proposed architecture is evaluated on a CPU-based shared harness and, in addition, on an NVIDIA RTX~A6000 GPU (Section~\ref{sec:gpu_results}); the GPU results show that the device shell is highly parallel (kernel-only throughput up to $780$~MB/s at $2048^2$) but that composite throughput is presently bound by the host-side schedule derivation, so a device-side derivation kernel is the main remaining performance optimization. The security guarantee is inherited from the selected AEAD primitive under nonce uniqueness and correct implementation; the shell is evaluated empirically for image-domain diffusion and does not constitute an additional formal security proof. The image-statistical evaluation covers natural (Kodak), aerial (UC~Merced), and medical (BraTS) imagery; the BraTS subset used here is a small public sample of 20 slices min--max-normalized to 8 bits, so byte-perfect protection of native 16-bit medical data and DICOM/NIfTI metadata is not yet demonstrated, and a larger clinical evaluation across modalities and acquisition protocols remains future work. The controlled ROI table uses a representative centered mask, and the complementary real-tumour-mask run (Section~\ref{sec:results}) validates recovery and block-granular timing on the actual BraTS masks; the archived record for that run carries no tamper field, so tamper rejection on real masks is not among its claims; its timing ratio still needs re-measurement on the reference host, and native-bit-depth lesion protection remains unvalidated. The Ascon profile is likewise measured only through an unoptimized reference implementation on the x86 host, which validates functionality, not constrained-device performance; representative measurements on Cortex-M- or ESP32-class hardware are outstanding. Separately, because the DNA stage is implemented exactly as a keyed byte-substitution family (Section~\ref{sec:shell_spec}), an ablation replacing the DNA-derived table family with an unstructured keyed substitution would isolate any contribution of the DNA rule structure specifically; we claim none, and the measurement is planned. The KMAC256 derivation adds a SHA-3-family primitive beside Ascon in the constrained profile, so a constrained node ships two families. Version~2 does not admit an alternative: substituting an Ascon-based PRF for the derivation layer changes every derived value, so it would have to be a distinct profile with its own identifier bound into the associated data and the key split, and its own test vectors, exactly as for the digest (Section~\ref{sec:scheme}). We note it as future work rather than as a permitted variation. The reported throughput reflects a portable NumPy/OpenSSL reference; a hand-optimized SIMD or GPU implementation is expected to narrow the gap between the shell and the AEAD core. Both AEAD profiles are also nonce-based: a repeated (key, nonce) pair is catastrophic for AES-256-GCM confidentiality and authentication, so deployments must enforce nonce uniqueness through the deterministic session-and-counter policy of Section~\ref{sec:nonce}. Finally, the DNA substitution indexes a $256\times256$ ($64$~KB) table with data-dependent addresses, which is the concrete cache-timing side channel that a constant-time build must close, for instance through bitsliced substitution or a padded scatter/gather; this is the stage that the constant-time audit noted in Section~\ref{sec:conclusion} targets.

\FloatBarrier
\section{Conclusion}\label{sec:conclusion}

ARCAE places a standardized, unmodified AEAD core, AES-256-GCM or Ascon-AEAD128, around a content-keyed DNA shell whose schedules come from an AEAD-protected digest through the standardized keyed derivation KMAC256. Indexed counter-form scheduling is what lets the two coexist: each block's schedule is derived by an independent keyed call on the key, nonce, digest and block index, never from previous ciphertext. The shell therefore sheds the sequential dependency that has slowed earlier content-aware ciphers, region-of-interest operation skips both the permutation and its schedule derivation outside the region, and the receiver rebuilds schedules only after the tag checks out.

Across natural, aerial and medical images the shell output is byte-identical on the two back-ends for all $2183$ images and no wrong key is accepted in $2183$ trials; the authenticated round trip and tamper rejection are measured on the $48$-image subset, and the ten real BraTS tumour masks are recovered exactly. That equality compares the pre-AEAD transform output rather than the complete package, so the acceleration costs nothing in reproducibility. The measured performance is a mixed result rather than a single headline figure. The primary, self-relative result is $4.44\times$ on eight cores over the scheme's own single-core figure at $2048^2$, and pre-scheduled device-shell frames batch across two GPUs at $1.93\times$ and $96.4\%$ efficiency. The comparison against our re-measured prior sequential design is reported in Table~\ref{tab:speedup_paper3} and Section~\ref{sec:results}, not here, because its denominator is an unpublished manuscript. That last measurement is batch concurrency over independent frames and does not by itself separate ARCAE from any stateless per-frame cipher; the within-frame claim rests on the span bound of Theorem~\ref{thm:depth} and the single-frame multicore results. Relative to the complete AEAD-only container the full construction is $5.7\times$ to $46\times$ slower on eight cores and $25\times$ to $127\times$ slower on one, across the reported image sizes; and the GPU transform, fast as it is at $780$~MB/s, is currently wrapped in a host-side schedule derivation that accounts for $86.5\%$ of the composite total.

Both halves of that result follow from one property. The derivation is per-block and independent, which is why the scheme parallelizes so cleanly. The version-2 indexed derivation removes the inter-block scheduling dependency; whether device-side derivation yields a practical improvement in transfer-inclusive throughput remains an implementation question, and the first target is the corresponding device-side derivation kernel and a transfer-inclusive re-measurement against AEAD-only GPU and CPU baselines. Beyond that we plan the substitution-family ablation of Section~\ref{sec:limitations}, an evaluation of the constrained profile on named constrained hardware (Cortex-M-, ESP32-, or RISC-V-class), a constant-time audit of the host-side stages against timing side channels, a clinical-scale study on native-bit-depth data that reaches well beyond the small BraTS sample used here, and a multi-node edge-cluster deployment that pipelines batched frames across gateways. Each of these sharpens one goal: authenticated, content-aware image protection that runs fast on the distributed infrastructure that carries it.

\FloatBarrier

\bibliography{references}

\section*{Statements and Declarations}

\bmhead{Funding}
The authors received no specific funding for this study.

\bmhead{Competing interests}
The authors declare that they have no competing interests.

\bmhead{Author contributions}
Mua'ad Alfarajat: conceptualisation, methodology, software, formal analysis, investigation, writing (original draft), writing (review and editing), supervision. Mustafa Ali Alzubi: software, validation, resources, investigation, writing (review and editing). Malik AL-Essa: investigation, data curation, validation, writing (review and editing). All authors read and approved the final manuscript.

\bmhead{Data and code availability}
The evaluation datasets are publicly available: the Kodak suite (\url{https://r0k.us/graphics/kodak/}), USC-SIPI (\url{https://sipi.usc.edu/database/}), the UC~Merced Land-Use dataset, and BraTS (on registration through the BraTS challenge and TCIA). The reference implementation, all experiment and table-generation scripts, the dataset manifests with per-file SHA-256 hashes and selection rules, the known-answer test vectors with every intermediate value, and the raw result files from the run reported here are openly archived at Zenodo under the MIT license: \url{https://doi.org/10.5281/zenodo.22056720}. This is the version-specific DOI for release~2.2.3, the release this article describes, so it resolves to exactly the code and results reported here; the concept DOI \url{https://doi.org/10.5281/zenodo.21998608} resolves to the latest release; earlier releases predate the outer-profile gate and the block-count validation of Algorithm~\ref{alg:dec}. The bundled \texttt{VERIFY.sh} reports its own totals rather than a number quoted here, and covers the NIST SP~800-185 KMAC256 known-answer test, the six published test vectors recomputed and compared byte for byte, package round trips including the padding path, eight of the ten package-modification classes each rejected at the first applicable validation gate, wrong-key trials, block-count validation on both the sending and the receiving side, the canonical ROI tail bits, the normative v2 decoder (version rejection, structural validation and the single public failure value on every malformed package), and the archived regressions. The primitive-layer and test-vector checks need only NumPy; the package-level checks additionally need an AES-256-GCM backend and are skipped, with a notice, when none is installed. PyCryptodome and PyTorch are optional and affect only speed and GPU support. The deposited scripts regenerate the reported tables and figures from the archived results bundle; each generator names the result file or fixed configuration value it consumes, and the construction diagrams are generated from their figure source rather than from measurement data.

\bmhead{Acknowledgements}
The authors acknowledge the Synchrotron-light for Experimental Science and Applications in the Middle East (SESAME) for providing the computational resources, including access to GPUs, used in this work.

\bmhead{Related submissions}
The design referred to throughout as our prior sequential design was under review elsewhere when this manuscript was submitted, and was supplied to the editor with it. It has since been published by an overlapping author group: Mua'ad Alfarajat, Abeer Al-Hyari, Ismail Altaharwa, Orabe Almanaseer and Malik Al-Essa, ``Authenticated Content-Aware Image Encryption Using HMAC-SHA-256, Dynamic DNA Coding, and a 2D-LSCM Hyperchaotic Map'', \emph{Cryptography} 10(6), 81 (2026), \url{https://doi.org/10.3390/cryptography10060081}. We disclose it because it serves as the comparison baseline in Tables~\ref{tab:positioning} and~\ref{tab:speedup_paper3} and in the secondary comparison of Section~\ref{sec:results}; the abstract reports only the self-relative multicore figure. The two manuscripts share no text, figures, tables or results. They differ in construction: the related manuscript uses HMAC-SHA-256, a 2D-LSCM chaotic schedule and ciphertext-chained sequential diffusion, whereas ARCAE replaces those with standardized AEAD framing, KMAC256 indexed schedules, verify-before-inverse decoding, private ROI control and multicore and GPU execution. The present work re-implemented that design in this paper's harness and re-measured it on this host, so the baseline figures reported here are our own measurements and are not quoted from the other manuscript.

\bmhead{ORCID}
Mua'ad Alfarajat: \url{https://orcid.org/0000-0003-2489-4857}. Mustafa Ali Alzubi: \url{https://orcid.org/0000-0001-8130-9808}. Malik AL-Essa: \url{https://orcid.org/0000-0002-0892-975X}.

\end{document}